\documentclass[12pt,a4paper]{article}
\usepackage[margin=29mm,headheight=16pt]{geometry}
\usepackage[T1]{fontenc}
\usepackage[utf8]{inputenc}
\usepackage{amsmath,amsthm,amssymb,mathpazo}
\usepackage[scaled=.91]{helvet}
\usepackage{microtype,booktabs,graphicx,xcolor,tikz,fancyhdr,listings,caption,setspace}
\usetikzlibrary{arrows.meta,positioning}
\usepackage[round,authoryear]{natbib}
\definecolor{navy}{HTML}{163753}
\definecolor{sea}{HTML}{027876}
\definecolor{rust}{HTML}{A54421}
\usepackage[colorlinks=true,linkcolor=sea,citecolor=sea,urlcolor=sea,pdftitle={Dynamic Spatial Panel Structural Equation Models: Estimation, Forecasting, and Shock Propagation},pdfauthor={Giovanni Cerulli}]{hyperref}
\usepackage{bookmark}
\newcommand{\note}[2]{\par\medskip\noindent\begingroup\setlength{\fboxsep}{9pt}\colorbox{sea!7}{\parbox{\dimexpr\linewidth-18pt}{\small\textsf{\color{sea}\bfseries #1}\quad #2}}\endgroup\par\medskip}
\newcommand{\fig}[2]{\begin{figure}[!htbp]\centering\includegraphics[width=.98\linewidth]{figures/#1.pdf}\caption{#2}\label{fig:#1}\end{figure}}

\newcommand{\topic}[1]{\clearpage\subsection{#1}}
\newcommand{\parttitle}[1]{\clearpage\section{#1}}

\newcommand{\tr}{\operatorname{tr}}

\newcommand{\code}[1]{\texttt{\detokenize{#1}}}
\newtheorem{prop}{Proposition}[section]
\newtheorem{thm}[prop]{Theorem}
\begin{document}
\thispagestyle{empty}
\noindent{\sffamily\bfseries\color{sea}RESEARCH PAPER \hfill January 2027}\par
\noindent\textcolor{sea}{\rule{\linewidth}{1.2pt}}\par
\vspace{7mm}
\noindent\parbox{\linewidth}{\LARGE\bfseries\color{navy}\raggedright
Dynamic Spatial Panel Structural\\
Equation Models: Estimation,\\
Forecasting, and Shock Propagation}\par
\bigskip
\noindent\textbf{Giovanni Cerulli} \\ \quad CNR--IRCrES
\\ \quad National Research Council of Italy
\\ \quad Research Institute on Sustainable Economic Growth

\par
\bigskip
\noindent{\sffamily\bfseries\color{sea}Abstract}\par
\noindent This paper examines how shocks propagate in dynamic spatial panel structural equation models. We combine equation-by-equation estimation and conditional forecasting with a decomposition of responses by transmission mechanism and destination. At each horizon, we distinguish paths that use only domestic lags, only network links or both. This allows us to separate domestic persistence from effects that leave an economy and return. In a Monte Carlo experiment with 1,000 panels, the estimated impact response is nearly unbiased on average, yet the cumulative response is underestimated in short panels. We apply the model to 50 economies linked by trade in intermediate products. Over a five-year holdout, country-specific historical means yield smaller GDP forecast errors overall than static or dynamic forecasts. In a simulation of a one-year increase in German government consumption, feedback through foreign suppliers accounts for about two percent of the ten-year domestic output gain. The estimated foreign response changes sign when we include year effects. The Python package \texttt{DynamicPanelSEM} and accompanying scripts reproduce the analysis.
\par\vfill
{\color{sea}\hrule height 0.5pt}
\vspace{5pt}
{\footnotesize\noindent \textit{Acknowledgements.} I thank Andrea Conte and Anabela Santos for the opportunity to develop this paper through our collaboration, and Matteo Pelagatti and Paolo Maranzano for the opportunity to present it at a seminar. Any remaining errors are my own.\par}
{\footnotesize\noindent \textit{Software availability.} The GitHub repository for the Python package \texttt{DynamicPanelSEM} is located at \url{https://github.com/GioCer73/DynamicPanelSEM}.\par}
\enlargethispage{32pt}{\footnotesize\noindent \textit{Replication materials.} The data and scripts for reproducing the results are available at\newline\url{https://github.com/GioCer73/DynamicPanelSEM-Replication}.\par}
\clearpage
\tableofcontents
\medskip
\note{Reading guide.}{For the main propagation analysis, start with Sections~\ref{sec:paths} and~\ref{sec:toy}. For the empirical workflow, follow the application from Section~\ref{sec:emp} through Section~\ref{sec:results}. Proofs are in Appendix~A. Appendix~D explains how to rerun and adapt the application.}
\parttitle{Introduction}
A rise in government purchases can raise domestic income and consumption within the same year. As demand for imported inputs changes, foreign suppliers may adjust production and, in turn, their purchases from the economy where the shock began. How much of the subsequent domestic response reflects adjustment within that economy, and how much has travelled through the network and returned?

We study this question using a dynamic spatial panel structural equation model (DSP-SEM). The structural equations describe how observed outcomes are jointly determined within each unit. Lagged outcomes transmit earlier changes across time and across units connected by a directed network. Depending on the application, the links may represent trade, geographical proximity or other economic relationships.

The distinction between the destination of a response and its transmission mechanism is central to the analysis. We compute the contribution of domestic, network and mixed paths for each origin, destination and horizon. This joint decomposition identifies the part of a domestic response that depends on foreign links, even when the network has no self-links. A three-country example shows how these contributions add up.

We derive the reduced form, examine identification and estimate the behavioural equations. We then assess stability and compare conditional forecasts with a historical benchmark. A Monte Carlo experiment examines how estimation errors affect the initial response to a shock and the cumulative response over ten years.

Our empirical application links 50 economies through trade in intermediate products. We simulate a one-year increase in German government consumption, translate the predicted changes into annual GDP gaps and compare cumulative output with the cost of the intervention. Repeating the experiment for each economy shows how the origin of the shock affects the distribution of output gains and losses.

\note{Supporting material.}{Appendices~A and~B give the proofs and econometric details. Appendix~C reports supplementary results. Appendix~D documents the Python implementation and the steps needed to reproduce the analysis.}

\topic{Related literature}
Two strands of research inform our approach. One explains how to model jointly determined outcomes across connected economies. The other traces the routes by which a shock reaches each economy.

Spatial simultaneous systems already allow interactions across outcomes and units \citep{kelejian2004,drukker2023}. The closest starting point for the present specification is the dynamic simultaneous panel of \citet{yang2019}. Dynamic spatial structural equations also appear in applied work such as \citet{valentini2013}. Spatial vector autoregressions provide a complementary way to organise feedback among multiple outcomes \citep{beenstock2007,digiacinto2010,yang2021}. We use economic theory to specify the relationships, timing and exclusion restrictions in each structural equation before deriving the reduced form.

The distinction between location and mechanism builds on two traditions. Spatial impact analysis follows direct and indirect effects over time \citep{debarsy2012,li2017}. Structural path analysis traces contributions along sequences of links \citep{defourny1984}. Grouping paths by mechanism lets us compute their contributions without enumerating every sequence.

Our application is related to global models that use foreign aggregates to connect national systems \citep{pesaran}. We impose common slopes across economies so that differences in the simulated responses can be traced to network positions and economic scale. This restriction limits the model's ability to capture country-specific behaviour. Production networks have a substantive role in research on international fiscal spillovers \citep{fiscal}. We borrow the economic question and use lagged exposure as a parsimonious approximation. The exercise does not clear bilateral markets or solve a global general equilibrium.

We build on the decomposition of shock responses into temporal, spatial and mixed paths presented by \citet{path}. We connect this decomposition to estimation and counterfactual analysis in a dynamic panel. Our recursions accommodate different domestic and network lag orders and preserve the origin and destination of each response. We then translate each component into annual output levels and assess how estimation error and model specification affect the results.

\parttitle{Building the system}
We build the model in stages, starting with simultaneous decisions within a single economy. We then introduce lags and links between economies and derive the reduced form for the network as a whole.

\subsection{Starting inside one unit}
A simple income and consumption model illustrates why the initial effect of a change in government purchases depends on how households respond within the same period.

Let $y_{it}$ be a column of $K$ outcomes for unit $i$ at date $t$. Begin with two outcomes, income $y$ and consumption $c$. Suppress indices temporarily. A stylised closure is
\[
 y=c+g+u_y,\qquad c=\beta y+u_c .
\]
An additional unit of purchases $g$ raises income, which changes consumption, which in turn feeds back to income. Solving once gives
\[
 \underbrace{\begin{pmatrix}1&-1\\-\beta&1\end{pmatrix}}_{B}
 \binom{y}{c}=\binom{g+u_y}{u_c},\qquad
 \frac{\partial(y,c)'}{\partial g}
 =\frac{1}{1-\beta}\binom{1}{\beta}.
\]
At $\beta=0.4$, the two effects are $1.667$ and $0.667$. Both occur on the intervention date. Iterating either number as a lag coefficient would create dynamics that the original equations never specified.

The matrix $B$ has unit diagonal because each equation is normalised on its own outcome. A right-hand-side slope enters $B$ with the opposite sign. Its determinant here is $1-\beta$. At $\beta=1$ the equations fail to determine a unique pair. Near one, small errors in the estimated slope can produce large changes in the multiplier.

A finite inverse solves a linear system. The narrative of successive rounds on the same date additionally requires convergence of the rounds. For example $\beta=1.2$ gives a finite inverse and a divergent geometric series. We shall use the simultaneous solution and keep its existence separate from convergence across calendar dates.

\note{Implementation.}{Write the order of the variables above the columns of $B$. Solve $Bv=\Gamma_{\cdot j}$ for each input $j$. This immediately checks the sign and units of the impact vector before any simulation.}

\topic{Adding memory and a directed network}

We now extend the structural system along two dimensions. First, we introduce temporal dependence by allowing past outcomes to affect current outcomes within each unit. Second, we introduce cross-unit interdependence through a directed network that governs how economic influences propagate across units.

Returning to the general case of $K$ outcomes, let $A_\ell$ denote the domestic coefficient matrix associated with lag $\ell$. Each row corresponds to a structural equation and each column to a lagged outcome. A nonzero off-diagonal entry allows past income, for example, to influence current investment within a country. The link crosses variables while remaining domestic.

Let \(W\) denote the \(N \times N\) network weight matrix describing the pattern and intensity of linkages among the \(N\) units in the system. Depending on the application, these weights may reflect geographical proximity, bilateral trade flows, financial exposures or other forms of interdependence. Each element \(w_{ij}\) measures the exposure of unit \(i\) to unit \(j\). The foreign vector relevant to unit \(i\) is therefore given by \(\sum_j w_{ij}y_{j,t-\ell}\). A change originating in unit \(j\) propagates through the network along column \(j\) of \(W\), whereas row \(i\) identifies the partners to which unit \(i\) is exposed. With asymmetric linkages, these two directions of exposure generally carry different weights.

Our working system is
\begin{equation}\label{eq:struct}
 B y_{it}=a_i
 +\sum_{\ell=1}^{p} A_\ell y_{i,t-\ell}
 +\sum_{\ell=1}^{q} C_\ell\sum_{j=1}^{N} w_{ij}y_{j,t-\ell}
 +\sum_{d=0}^{D}\Gamma_d x_{i,t-d}+u_{it}.
\end{equation}
The $K\times K$ matrix $B$ captures contemporaneous structural
relationships among outcomes within each unit. The vectors $a_i$
absorb time-invariant differences in intercepts across units.
The $K\times K$ matrices $A_\ell$ and $C_\ell$ capture domestic
autoregressive effects and spatial spillovers, respectively.
The corresponding lag orders, $p$ and $q$, are allowed to differ,
providing flexibility in modelling the temporal patterns of
domestic persistence and network propagation. The $K\times P$
matrices $\Gamma_d$ map the $P$ external inputs into the structural
equations, with a maximum lag of $D$. Common slopes across units
constitute a substantive pooling restriction. Innovations may be
correlated across equations.

\note{Timing convention.}{Every network link consumes at least one period. A contemporaneous spatial multiplier would spread input across countries on impact and require a different initial classification.}

\topic{Moving from equations to operators}
To follow a shock across the network, we first solve for current outcomes within each country. We then combine these country equations to describe how past outcomes in any one country affect the others.

Define $F_\ell=B^{-1}A_\ell$, $S_\ell=B^{-1}C_\ell$ and $G_d=B^{-1}\Gamma_d$. These quantities are computed once for a fixed fitted system. For example, even when only exports respond structurally to foreign income, $S_1$ can have several nonzero rows.

Stack countries first, keeping all outcomes of each country together. Write $Y_t=(y_{1t}',\ldots,y_{Nt}')'$ and stack $X_t$ similarly. With $I_N$ the identity of size $N$, form
\begin{align}
 T_\ell&=I_N\otimes F_\ell,& P_\ell&=W\otimes S_\ell,& H_\ell&=T_\ell+P_\ell.\label{eq:ops}
\end{align}
The $(i,j)$ block is $1\{i=j\}F_\ell+w_{ij}S_\ell$. Inspection of a single block is a useful safeguard against interchanging countries and outcomes. Every operator here is $NK\times NK$. By contrast $I_N\otimes G_d$ has $NP$ columns.

The reduced form is
\[
 Y_t=\alpha+\sum_{\ell=1}^L H_\ell Y_{t-\ell}
 +\sum_{d=0}^D (I_N\otimes G_d)X_{t-d}+U_t^* .
\]
Here $\alpha$ stacks $B^{-1}a_i$ and $U_t^*$ stacks $B^{-1}u_{it}$. A structural disturbance and a change in a reduced outcome therefore have different initial conditions. Stating which one initiates the experiment prevents a second application of $B^{-1}$.

\noindent\begin{minipage}{\linewidth}
\setlength{\parskip}{3pt}
Table~\ref{tab:operators} summarises the main matrices introduced
above, together with their dimensions and economic interpretation.
It highlights how the domestic and spatial components of the
reduced form combine into a single transition operator governing
the dynamics of the entire network.

\begin{center}
\centering
\captionsetup{type=table}
\caption{Main matrices and operators of the dynamic spatial system}
\label{tab:operators}
\small
\begin{tabular}{@{}lll@{}}
\toprule
Object & Dimension & Interpretation \\
\midrule
$B$       & $K\times K$   & Contemporaneous domestic relationships \\
$A_\ell$  & $K\times K$   & Structural domestic lagged effects \\
$C_\ell$  & $K\times K$   & Structural spatial lagged effects \\
$\Gamma_d$& $K\times P$   & Structural input effects \\
$W$       & $N\times N$   & Network weight matrix \\
\midrule
$F_\ell$  & $K\times K$   & Reduced domestic transition \\
$S_\ell$  & $K\times K$   & Reduced transition per unit of exposure \\
$G_d$     & $K\times P$   & Reduced input response \\
\midrule
$T_\ell$  & $NK\times NK$ & Domestic transition operator \\
$P_\ell$  & $NK\times NK$ & Spatial transition operator \\
$H_\ell$  & $NK\times NK$ & Overall transition operator \\
\bottomrule
\end{tabular}
\end{center}
For large panels, states can be stored as $N\times K$ arrays $Z$.
The same transition can then be computed as
$ZF_\ell'+WZS_\ell'$. This identity reduces the computational
burden and provides an independent check on the stacking convention.
\end{minipage}

\parttitle{Identification and estimation}

Having established the structural specification of the model and
derived its reduced form, we now turn to the econometric issues
involved in taking the system to the data. We begin by distinguishing
three fundamental requirements concerning the solvability of the
structural system, the identification of its parameters and the
validity of its use for policy analysis. We then discuss the
estimation of individual behavioural equations, paying particular
attention to contemporaneous endogeneity and the choice of
instruments. Finally, we examine the diagnostic checks that should
precede the simulation of shocks and their propagation through
the network.

\subsection{Three separate requirements}
First, we ask whether a proposed parameter vector yields a unique solution. For the contemporaneous system this is a rank condition on $B$. Second, we ask whether the data identify that vector. Third, we ask whether the equations would remain valid if a policymaker changed an input. An inverse, a first stage and a policy argument address different requirements.

Consider the consumption equation in the opening example, now with lagged consumption and an intercept. Income responds to the consumption innovation through the accounts. A regression of consumption on income can therefore pick up movements generated by its own error. A candidate instrument is government consumption if it shifts income and affects private consumption only through income conditional on the controls.

That exclusion is contestable. Purchases may substitute directly for private services. Households may anticipate taxes. Fiscal authorities may react to news about private demand. Annual observations allow considerable time for these mechanisms to operate. We retain the example because it makes the exclusion transparent and empirically consequential.

For an equation with $r$ current endogenous regressors, the order condition requires at least $r$ excluded instruments. The rank condition requires $r$ independent directions of prediction after removing included controls. Multiple instruments predicting the same combination cannot recover separate coefficients. In a just-identified equation the exclusion itself cannot be assessed with an overidentification test.

\note{Before estimation.}{For every endogenous right-hand-side variable, write down the excluded source of variation, its proposed transmission route and one reason the exclusion might fail. A large conventional first-stage statistic cannot answer the last question.}

Our policy calculation holds the fitted coefficients fixed. A causal interpretation would additionally require credible timing or external variation and policy invariance. Structural fiscal identification and the sensitivity of multiplier estimates to design choices are discussed by \citet{blanchard} and \citet{ramey}.

\topic{Estimating each behavioural equation}
We estimate the behavioural equations separately, using a within
transformation to eliminate country-specific fixed effects and
instrumental variables to address contemporaneous endogeneity
whenever present.

The estimation procedure begins by constructing all lags on a
sorted calendar and removing observations with missing values
in any variable required by the equation. For each retained column,
we then subtract the country mean computed over the resulting
estimation sample. This order matters. Subtracting the full-panel
mean before losing a lag generally fails to eliminate the
equation-sample mean.

Write $y$ for a transformed dependent variable, $X$ for all its regressors, and $Z$ for included exogenous regressors and excluded instruments. With full column rank, the within two-stage estimator is
\[
 \widehat\theta=(X'P_ZX)^{-1}X'P_Zy,
 \qquad P_Z=Z(Z'Z)^{-1}Z'.
\]
The first stage projects each endogenous column onto $Z$. The second regresses $y$ on the resulting fitted columns and included regressors. Inference uses structural residuals $y-X\widehat\theta$. Substituting fitted income here would remove a component of the structural error that matters for uncertainty. With no current endogenous regressor the application uses within least squares.

The behavioural equations have separate intercepts. For forecasting, one can restore them by taking country means of the original outcome minus the original regressors times their fitted coefficients. Also, we apply $B^{-1}$ to the vector of structural intercepts when moving to the reduced form.

Fixed effects remove time-invariant heterogeneity. Dynamic regressors can still correlate with transformed innovations \citep{nickell1981}. Increasing the number of countries with a fixed short history need not remove that bias. Alternative approaches include moment estimators and spatial panel likelihood methods under their respective assumptions \citep{arellano1991,yu2008,elhorst2012}. The present workflow deliberately keeps the estimator simple enough to inspect. Section~\ref{sec:mc} quantifies its finite-sample behaviour in a known design.

\note{Interpretation.}{The application treats lagged regressors as predetermined before transformation. Strict orthogonality after demeaning is an approximation. Residual dependence, omitted global factors and measurement error can all compromise it.}

\topic{Model diagnostics before simulation}
Before using the estimates in a simulation, we examine the evidence for the identifying assumptions and check whether the fitted system could amplify estimation errors.

We begin with the first stage and report the coefficient of the excluded variable and its uncertainty under plausible dependence structures. A pooled regression may treat a common international cycle as many independent observations. Clustering by country allows serial dependence inside a country. Clustering by year allows a global disturbance to affect all countries in that year. Each calculation leaves another form of dependence untreated \citep{cameron}.

Next, we can inspect the structural residuals. We can record the within fit, the association of adjacent residuals and the mean of contemporaneous country-pair correlations over time. A large positive pair mean suggests that common shocks deserve explicit attention. Adding unrestricted time effects changes the identifying variation to deviations from a common annual component. In the network regression the weighted lag must be constructed before removing its annual mean.

Weak instruments warrant special treatment \citep{staiger}. For a candidate consumption slope $b$, move $b y_{it}$ to the left-hand side and test the excluded variable in the transformed regression. Inverting that test over $b$ gives an Anderson--Rubin type acceptance set \citep{ar}. It can be disconnected or extend indefinitely. Appendix~B gives a calculation that avoids an arbitrary search grid.

Finally, we can check the condition number of $B$ and the eigenvalues of the dynamic system. These address numerical and dynamic amplification. A stable transition can carry a poorly identified impact vector for many dates. Conversely, precise short-run coefficients can generate a fragile long-horizon sum near a stability boundary.

\note{Diagnostic sequence.}{Check sample alignment, instrument relevance and exclusion, residual dependence, contemporaneous conditioning, dynamic stability and predictive performance. Each check has a distinct failure mode. Keep unsuccessful checks visible in the results.}

We first derive the responses conditional on the fitted coefficients. We then examine how sampling uncertainty affects those responses.

\parttitle{The anatomy of shock propagation}\label{sec:paths}
We examine how a shock persists within a unit, spreads across the network and can return to its origin. At each horizon, we measure how much each path contributes to the response of each unit.

\subsection{Specifying the intervention before the response}

We now examine how an exogenous intervention affects the outcomes
of the system over time and how its effects propagate across
countries through the network. The starting point is to distinguish
the effects generated directly by the intervention from those
arising through domestic persistence and international spillovers.

To this end, consider two alternative trajectories of the economy.
The first represents a reference scenario in the absence of the
intervention, while the second describes the evolution of the
economy under the intervention. Both trajectories share the same
initial history, intercepts and innovations, so that any difference
between them can be attributed to the intervention.

Let $\delta$ denote the difference between the intervention and
the reference scenarios, and let $h=0$ denote the date at which
the intervention begins. In particular, $\delta X_h$ represents
the change in the vector of external inputs at horizon $h$, while
$r_h=\delta Y_h$ represents the corresponding change in the vector
of endogenous outcomes across all countries. Both trajectories
coincide prior to the intervention, implying that $\delta X_h=0$
and $r_h=0$ for all $h<0$.

Subtracting the reduced-form equations of the two scenarios
yields the following recursive system:
\begin{align}
 b_h &= \sum_{d=0}^{D}
 (I_N\otimes G_d)\delta X_{h-d},
 \label{eq:direct_input}\\
 r_h &= b_h
 +\sum_{\ell=1}^{\min(p,h)}
 (I_N\otimes F_\ell)r_{h-\ell}
 +\sum_{\ell=1}^{\min(q,h)}
 (W\otimes S_\ell)r_{h-\ell}.
 \label{eq:forced}
\end{align}

Equation~\eqref{eq:direct_input} defines the direct contribution
of the intervention to endogenous outcomes at horizon $h$.
This contribution depends on both current and past changes in
the external inputs, weighted by their corresponding reduced-form
coefficient matrices. It therefore includes any delayed effects
of the intervention operating through the distributed lags of
the external inputs.

Equation~\eqref{eq:forced} describes the total response of the
system at horizon $h$ and distinguishes three components.
The first, $b_h$, captures the direct contribution of the
intervention. The second captures domestic persistence, whereby
past changes in endogenous outcomes within each country affect
its current outcomes. The third captures spatial propagation,
whereby past changes in the outcomes of other countries are
transmitted through the network according to the weights in $W$.
The two propagation mechanisms are allowed to operate over
different temporal horizons, as determined by the lag orders
$p$ and $q$, respectively.

For notational convenience, let $L=\max\{p,q\}$ and adopt
the convention that $F_\ell=0$ for $\ell>p$ and $S_\ell=0$
for $\ell>q$. Using the transition operators introduced in
equation~\eqref{eq:ops}, we can then write
\[
 H_\ell=I_N\otimes F_\ell+W\otimes S_\ell,
 \qquad \ell=1,\ldots,L,
\]
so that equation~\eqref{eq:forced} admits the more compact
representation
\begin{equation}
 r_h=b_h+\sum_{\ell=1}^{\min(L,h)}H_\ell r_{h-\ell}.
 \label{eq:forced_compact}
\end{equation}
This representation preserves the distinction between domestic
and spatial lag structures while simplifying the recursive
computation of the response.

To illustrate the economic meaning of this recursion, consider
a one-year increase in government consumption in Germany.
At the time of the intervention, the response is entirely
determined by its contemporaneous effect, so that
\[
 r_0=b_0.
\]
One year later, assuming that both propagation mechanisms
include a first lag, the response becomes
\[
 r_1=
 \underbrace{b_1}_{\text{Direct input effect}}
 +\underbrace{(I_N\otimes F_1)r_0}_{\text{Domestic persistence}}
 +\underbrace{(W\otimes S_1)r_0}_{\text{Spatial propagation}}.
\]
The first term captures any delayed effect of the original
fiscal intervention. The second captures the persistence of
the initial response within Germany, while the third captures
its transmission to trading partners through the network.
At subsequent horizons, changes in foreign outcomes may, in
turn, feed back into the German economy. Consequently, even
a temporary fiscal intervention can generate persistent
domestic effects, international spillovers and feedback
effects returning to the country of origin.

The framework accommodates three different types of
experiments. An initial-state impulse introduces a change
$v$ directly into the vector of endogenous outcomes at date
zero. A unit structural innovation in equation $k$ of country
$i$ generates an initial response given by
$e_i\otimes B^{-1}e_k$, where $e_i$ and $e_k$ are the
corresponding country and equation selection vectors.
Finally, an intervention in an external input generates a
sequence of direct contributions $b_h$, determined by the
duration of the intervention and the lag structure of the
external inputs. In all three cases, the subsequent endogenous
propagation is governed by the same transition operators.

\bigskip
\noindent
\textit{The impulse response kernel}. To characterise the propagation mechanism independently of
the particular intervention under consideration, it is useful
to introduce the impulse response kernel. Let $K_h$ denote
the $NK\times NK$ matrix that maps an initial change in
endogenous outcomes into its effect $h$ periods later, in
the absence of further interventions.

Starting from $K_0=I_{NK}$ and setting $K_h=0$ for $h<0$,
the impulse response kernel is obtained recursively as
\begin{equation}
 K_h=\sum_{\ell=1}^{\min(L,h)}
 H_\ell K_{h-\ell},\qquad h\geq 1.
 \label{eq:kernel}
\end{equation}

For example, the first two propagation matrices are
\[
 K_1=H_1,\qquad
 K_2=H_1^2+H_2,
\]
where $H_2=0$ if $L<2$. The expression for $K_2$ illustrates
how an initial change can affect outcomes two periods later
through two successive first-order transitions or through
a single second-order transition. Each of these transitions
may involve domestic or spatial interactions.

\pagebreak
Once the impulse response kernel has been obtained, the total
response to an arbitrary sequence of external inputs can be
expressed as
\begin{equation}
 r_h=\sum_{j=0}^{h}K_{h-j}b_j.
 \label{eq:convolution}
\end{equation}

Equation~\eqref{eq:convolution} shows that each direct
contribution $b_j$ generates its own sequence of subsequent
effects. The total response observed at horizon $h$ is obtained
by adding together the effects of all contributions occurring
between dates zero and $h$, each propagated for the corresponding
number of periods. This representation allows us to evaluate
temporary, permanent or more complex intervention paths within
a common analytical framework.

\topic{Classifying propagation paths}
To measure the contribution of each transmission mechanism, we group paths according to the links they use. Each path must enter the total exactly once.

We classify a transition as \textit{temporal} if it uses $T_\ell$ and as \textit{spatial} if it uses $P_\ell$. A network transition advances time as well. The term pure spatial refers to the type of link and allows elapsed time. The term mixed requires at least one transition of each type.

For one lag, put $H=T+P$. At the second horizon,
\[
 H^2=T^2+P^2+TP+PT.
\]
The rightmost operator acts first. The product $TP$ moves through the network and then uses domestic memory. The product $PT$ stores the response domestically before it moves abroad. Because $FS$ can differ from $SF$, replacing the two products by $2TP$ generally fails.

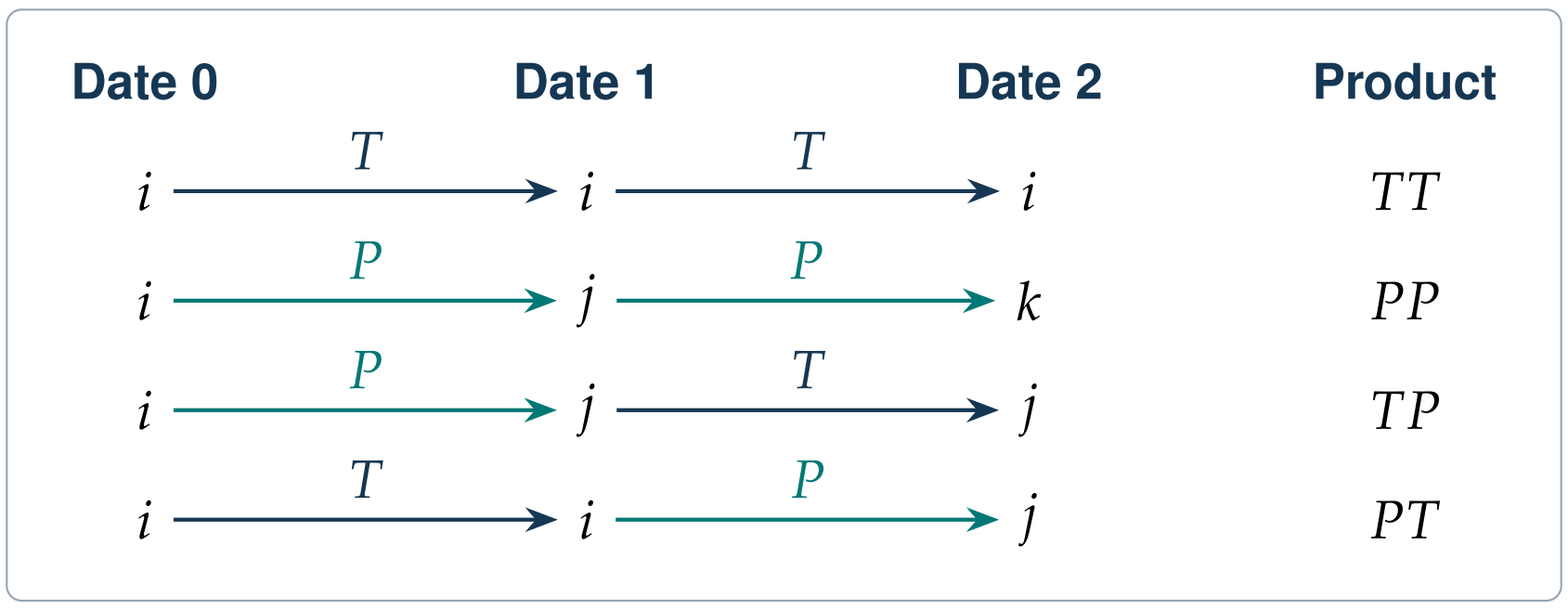
\begin{figure}[!htbp]
\centering
\begin{tikzpicture}[x=3.15cm,y=.78cm,>=Stealth,font=\small]
\node[font=\sffamily\small\bfseries,text=navy] at (2.85,1){Product};
\foreach \x/\t in {0/0,1/1,2/2}{\node[font=\sffamily\small\bfseries,text=navy] at (\x,1){Date \t};}
\foreach \r/\a/\b/\c/\n in {0/i/i/i/TT,1/i/j/k/PP,2/i/j/j/TP,3/i/i/j/PT}{
\node (a\r) at (0,-\r){$\a$};\node (b\r) at (1,-\r){$\b$};\node (c\r) at (2,-\r){$\c$};
\node at (2.85,-\r){$\n$};}
\foreach \r in {0,3}{\draw[->,navy,thick](a\r)--node[above]{$T$}(b\r);}
\foreach \r in {1,2}{\draw[->,sea,thick](a\r)--node[above]{$P$}(b\r);}
\foreach \r in {0,2}{\draw[->,navy,thick](b\r)--node[above]{$T$}(c\r);}
\foreach \r in {1,3}{\draw[->,sea,thick](b\r)--node[above]{$P$}(c\r);}
\draw[navy!45,rounded corners=3pt]
  ([shift={(-9pt,-7pt)}]current bounding box.south west)
  rectangle ([shift={(9pt,7pt)}]current bounding box.north east);
\end{tikzpicture}
\caption{Two-step propagation paths from unit $i$. Arrows show domestic ($T$) and network ($P$) transitions in chronological order. In each product, the rightmost operator acts first.}
\label{fig:two-step-paths}
\end{figure}

Figure~\ref{fig:two-step-paths} illustrates the four terms in $H^2$. The last two rows show how a shock can reach the same destination at the same date by crossing the network at different times.

For $h\ge1$ the three mechanism matrices are
\[
 K_h^T=T^h,\quad K_h^P=P^h,\quad
 K_h^M=H^h-T^h-P^h .
\]
The residual is an exact sum of mixed products. It has no statistical error term. It can be negative even when the total response is positive. At $h=0$ all three propagated components are defined as zero. The identity belongs entirely to the input.

\topic{Handling different propagation lengths}
When domestic and network effects have different lag orders, several routes can reach the same date in different numbers of steps. We show how to count them by elapsed time.

Consider two domestic lags and one network lag. A response at date two has two possible clocks. It may have travelled once at lag two or twice at lag one. In symbols,
\[
 K_1=T_1+P_1,\qquad K_2=T_2+(T_1+P_1)^2 .
\]
The term $T_2$ is pure temporal. At date three both $T_2P_1$ and $P_1T_2$ are mixed. The clock adds lag lengths, whereas the class depends only on the types present. If a network lag of length two is also allowed, $P_2$ reaches a foreign country at date two using only one edge.

The computational rule is short. Run the impulse recursion three times, with the full operators, domestic operators alone and network operators alone. Give each run the same identity at zero. At each strictly positive horizon subtract the last two kernels from the first to obtain the mixed kernel. For an arbitrary input path remove each run's zero-transition part before making the subtraction.

\note{Key result.}{Let $r^{T*}$ and $r^{P*}$ be responses computed using only one type of transition, each including the original input. The mixed response is $r-r^{T*}-r^{P*}+q$. The final addition restores the input removed twice.}

A companion matrix also handles unequal lags. Its lower rows shift stored values from one slot to another. Treating every shift as a domestic transition incorrectly turns a single spatial lag of length two into a mixed path. Using separate companions with the same shift rows, then extracting the top response block, avoids this problem. Appendix~A proves the rule using ordered products.

\topic{Recording the destination independently}
We now ask where each component of the response ends up. Keeping track of destinations separately allows us to identify the part of a domestic response that has travelled abroad.

For an outcome $k$ and a source variable $b$, extract one scalar from each country block of a kernel. The resulting $N\times N$ matrix is
\[
 D_h^{kb}=(I_N\otimes e_k')K_h(I_N\otimes e_b).
\]
For an external input replace the last selector with the relevant reduced impact vector and sum over its dated entries. Row $i$ receives a response from origin $j$ in column $j$. For one origin write
\[
 d_j=D_{jj},\quad f_j=\sum_{i\ne j}D_{ij},\quad a_j=d_j+f_j.
\]
These are direct, indirect and total responses. If origins receive equal weight, the mean direct effect is $\tr(D)/N$ and the mean total is $\mathbf1'D\mathbf1/N$. Their difference is the mean indirect effect. A row sum instead measures one destination's response to simultaneous unit inputs at all origins.

Table~\ref{tab:mechanism-destination} shows how both domestic persistence and feedback from abroad contribute to the direct effect.

\begin{table}[!htbp]
\centering
\caption{Response components by mechanism and destination}
\label{tab:mechanism-destination}
\small
\begin{tabular}{@{}lll@{}}\toprule
Mechanism & At origin & Elsewhere \\\midrule
Local input & Impact or later forcing & Zero \\
Temporal only & Domestic memory & Zero \\
Spatial only & Network return & Network transmission \\
Mixed & Return with memory & Transmission with memory \\
\bottomrule\end{tabular}
\end{table}

\noindent
We assume a local intervention and contemporaneous interactions confined to each country. When $w_{ii}=0$ the first network transition cannot end at its source. At two network transitions, $(W^2)_{ii}=\sum_j w_{ij}w_{ji}$ records reciprocal links. At three transitions, a directed cycle can generate a return even without a reciprocal pair.

Direct effects and domestic memory answer different questions. One can quantify the difference by computing the domestic response with the network disabled while holding all other coefficients fixed. Its difference from the original domestic path is the sum of spatial and mixed returns. Re-estimating the equations after deleting the network would also change other parameters and answer a different question.

\topic{Shock propagation in a three-country network}\label{sec:toy}
We trace a unit impulse in country A through a three-country network and calculate how much returns through its partners.

Use one outcome per country, $T=0.4I_3$, $P=0.3W$ and
\[
 W=\begin{pmatrix}0&.75&.25\\.60&0&.40\\.20&.80&0\end{pmatrix}.
\]
At date zero place one unit in A. At date one, A retains $0.4$. Countries B and C receive $0.3(0.60)=0.18$ and $0.3(0.20)=0.06$. These are entries from the first column. Reading the first row would give $0.225$ and $0.075$.

At date two the domestic contribution in A is $0.4^2=0.16$. The return via B is $0.3(0.75)(0.18)=0.0405$. The return via C is $0.3(0.25)(0.06)=0.0045$. Together they raise the direct effect to $0.205$ (Table~\ref{tab:toy}). About 22 percent of the direct effect has travelled through other countries.

\begin{table}[!htbp]\centering\caption{A unit impulse in A. The final three columns split A's propagated response. The initial unit occupies a separate input account.}\label{tab:toy}\small\setlength{\tabcolsep}{4pt}\renewcommand{\arraystretch}{1.1}\begin{tabular}{@{}lrrrrrr@{}}\toprule
Step & A & B & C & Local A & Network A & Mixed A\\
\midrule
0 & 1.0000 & 0.0000 & 0.0000 & 0.0000 & 0.0000 & 0.0000\\
1 & 0.4000 & 0.1800 & 0.0600 & 0.4000 & 0.0000 & 0.0000\\
2 & 0.2050 & 0.1512 & 0.0912 & 0.1600 & 0.0450 & 0.0000\\
3 & 0.1229 & 0.1083 & 0.0851 & 0.0640 & 0.0049 & 0.0540\\
4 & 0.0799 & 0.0757 & 0.0674 & 0.0256 & 0.0033 & 0.0510\\
\bottomrule\end{tabular}
\end{table}

For B at date two, the pure spatial route through C contributes $0.3(0.4)(0.06)=0.0072$. Domestic memory before or after a network step adds $2(0.4)(0.18)=0.144$. The two terms coincide here because domestic memory is a scalar times the identity. Their sum gives $0.1512$.

\note{Numerical check.}{The three date-two outcomes sum to $0.4474$. The common row sum of $T+P$ is $0.7$, yet $0.7^2=0.49$. Row normalisation preserves a uniform initial vector. It does not generally preserve a column total.}

\topic{Detecting the first mixed return}
We next ask when a shock can first return to A along a path that also includes a domestic adjustment.

\fig{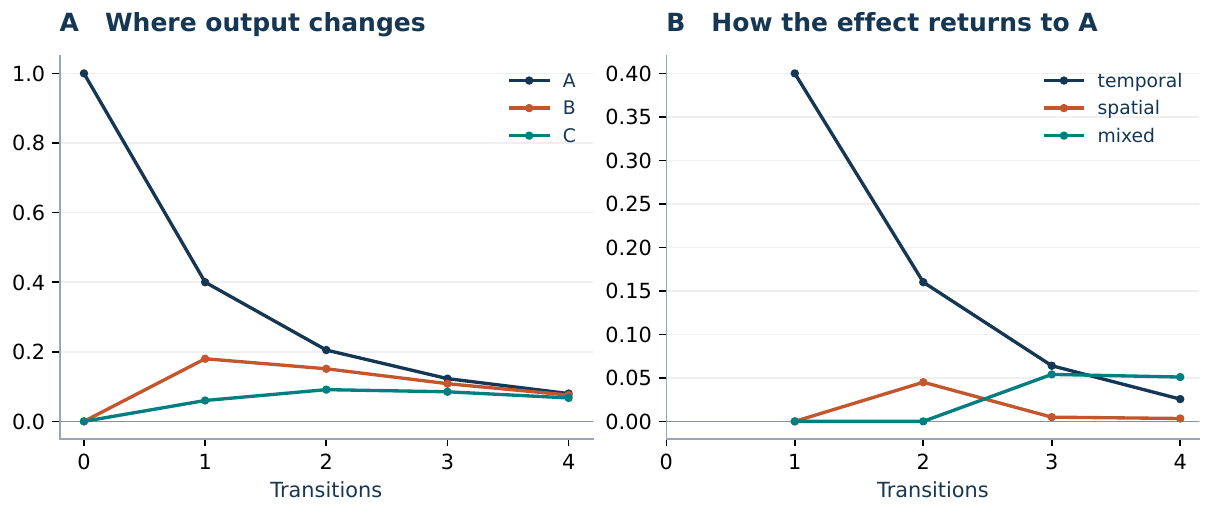}{The left panel follows destinations. The right panel follows only the part ending in A after at least one transition. Mixed returns first appear at step three.}

A route that leaves A and comes back needs at least two network steps. A mixed return also needs a domestic step. With one-period lags the earliest possible date is therefore three. The domestic step may occur before departure, between the network steps or after the return. In this example the three placements give the same scalar contribution. The sum is
\[
 3(0.4)(0.3)^2(W^2)_{AA}=3(0.4)(0.045)=0.054 .
\]
The pure network return at that date follows triangular paths. Its size is $0.3^3(0.75\cdot0.40\cdot0.20+0.25\cdot0.80\cdot0.60)=0.00486$. Adding domestic memory $0.064$ gives $0.12286$.

A two-country example with no self-links would miss the triangle. A symmetric three-country network would conceal the row-versus-column error. The small asymmetric system makes both issues observable before fitting a large panel.

An analyst can extend this exercise by setting the domestic lag-two operator to $-0.15I_3$. The replication code enumerates every admissible ordered sequence through date ten and compares class sums with separate impulse recursions. This provides a direct test of the multi-lag reasoning even though the macroeconomic application uses one lag.

\parttitle{Stability, forecasting and economic measurement}
The interpretation of a simulated response depends on how long it persists, how well the model predicts observed outcomes and how the response is measured. We examine each issue before turning to the empirical exercises.

\subsection{Checking the horizon that the data can support}
We first establish when the effect of a temporary shock eventually dies out. This condition matters when we extend a simulation beyond the observed sample or sum responses over an infinite horizon.

With one lag the effect of an initial perturbation is $H^h v$. Every initial perturbation dies out precisely when the spectral radius $\rho(H)$ is below one. For several lags stack the current and previous states into a companion vector and apply the same criterion to its transition matrix $\mathcal H$ \citep{lutkepohl2005}. The relevant dimension is $NKL$.

Three checks serve different purposes. The full radius governs the observed system. The temporal radius governs a run with the network disabled. The spatial radius governs a run with domestic transitions disabled. Cancellation can make the first stable while one restricted calculation diverges. For example, with $T=1.1I$ and $P=-0.3I$, the combined radius is $0.8$. This algebraic example allows self-links. It explains why we check the restricted operators separately before reporting limiting class sums.

For a stable system the cumulative impulse kernel is
\[
 \sum_{h=0}^{\infty}K_h=\left(I_{NK}-\sum_{\ell=1}^L H_\ell\right)^{-1}.
\]
It also maps a permanent constant forcing into the limiting state difference. A temporary forcing, by contrast, eventually disappears from a stable state. Whether a measured level retains a difference depends on how that level is reconstructed.

\pagebreak
\note{Stability and scale.}{A radius below one permits transient amplification. It gives no upper bound of one on a fiscal multiplier. Report the impact vector, the early response profile and the distance of the radius from one.}

A stationary stochastic interpretation also requires assumptions on the driving process and initialisation. Here stability concerns differences between conditional paths. Common trends in the original levels are compatible with decaying differences in the modelled changes.

\topic{Comparing conditional forecasts}
To assess predictive performance, we compare forecasts that differ in how they update the information available after the forecast origin.

A static one-step forecast uses actual lagged outcomes. A dynamic forecast starts from the same history and feeds earlier predictions back into subsequent dates. For a network model the feedback must update all units together. Placing an already forecast country into a partner average for the same date introduces an unintended contemporaneous link.

For one lag and an $N\times K$ state, the complete update is
\[
 \widehat Z_t=\widehat A^*+Z_{t-1}\widehat F'
       +W Z_{t-1}\widehat S'+X_t\widehat G' .
\]
Rows of $\widehat A^*$ contain reduced intercepts. For dynamic forecasts, replace $Z_{t-1}$ by its prediction after the first step. In the application of this study, the input contains observed government consumption changes and a reconciliation residual set to zero in the holdout. Feeding the observed residual into the forecast would use current GDP and its components.

At a fixed forecast origin freeze the estimates, the network and all scaling information. Specify which future inputs are assumed known. Use the same country dates to compute each method's errors. An interpretable loss in scaled units is
\[
 \mathrm{RMSE}_k=\left[\frac1{N H}\sum_{i=1}^N\sum_{h=1}^H
 (z_{ik,t+h}-\widehat z_{ik,t+h})^2\right]^{1/2}.
\]
We compare the static and dynamic forecasts with a simple benchmark. For each country and outcome, the benchmark predicts the average annual change observed in the training period at every forecast horizon.

A conditional forecast asks what the equations predict given other inputs. A scenario difference instead specifies two inputs and holds remaining shocks common. The latter can be computed without a good unconditional forecast. Poor forecasts still warn that important adjustment mechanisms may be missing, especially when errors move together across countries.

\topic{Translating changes into levels and ratios}
The model predicts changes in output, whereas the policy question concerns the additional output produced each year. We can however recover annual level differences and compare their cumulative value with the cost of the intervention.

Let $s_i$ be a fixed reference scale and $z_{it}=100(Y_{it}-Y_{i,t-1})/s_i$. If $r_{ih}$ is the scenario difference in $z$, the difference in the level of output is
\[
 L_{ih}=\frac{s_i}{100}\sum_{j=0}^h r_{ij}.
\]
The same linear transformation applies to each mechanism. With log changes one would need to specify a convention for attributing nonlinear interactions after exponentiation.

For a programme with additional real outlays $D_{oh}$ at origin $o$ and destination set $J$, define
\[
 M_{J,o}(H)=\frac{\sum_{h=0}^H\sum_{i\in J} L_{ih}}
 {\sum_{h=0}^H D_{oh}} .
\]
The denominator is the extra expenditure level, summed over programme years. It is not the sum of expenditure changes, which vanishes for a completed pulse. We use undiscounted quantities. For present values the same stated discount schedule should weight both sums.

For an input loading $v$ with no delayed loading, $q_0=v$, $q_1=-v$. The response in changes is $(K_h-K_{h-1})v$ with $K_{-1}=0$. Summing through $h$ gives $K_hv$. This identity explains why an output level gap can vanish while its cumulative sum approaches a nonzero constant.

\note{Two uses of the word cumulative.}{Integrating changes once recovers an annual output level gap. Adding those annual gaps computes accumulated output. A graph of the second object should never be labelled as the percentage change in annual GDP.}

The scaling also changes aggregation. Equal percentage-point responses in two economies generally imply different amounts of output. Convert each destination at its own scale before adding countries. Only then divide by the origin's cost.

\parttitle{A controlled experiment with known parameters}\label{sec:mc}
A Monte Carlo experiment lets us compare estimated responses with their known values. We examine how errors in individual coefficients affect the cumulative response at home and abroad, and how these errors change with panel length.

\subsection{Can we recover a path as well as a coefficient?}
We simulate all outcomes under a design in which the exclusion restriction holds by construction. We use the same trade network and GDP scales as in the empirical application. Observed trade flows determine exposure, while the macroeconomic disturbances are simulated independently.

The system comprises five endogenous variables: output $Y$,
private consumption $C$, investment $I$, imports $M$ and
exports $X$, together with an exogenous government consumption
variable $G$. At each date $t$, each variable is represented
by an $N\times 1$ column vector collecting the corresponding
observations for the $N=50$ countries.

Consistently with the empirical application presented below,
the simulated variables are interpreted as annual changes
in economic aggregates expressed in percentage points of
each country's 2015 GDP. The Monte Carlo experiment generates
these variables directly in their normalised units.

Omitting country-specific intercepts for clarity, the
data-generating process is specified as follows
\begin{align*}
 Y_t&=C_t+I_t+G_t+X_t-M_t, & C_t&=cC_{t-1}+\beta Y_t+u_{C,t},\\
 I_t&=iI_{t-1}+lY_{t-1}+u_{I,t}, & M_t&=mM_{t-1}+nY_{t-1}+u_{M,t},\\
 X_t&=xX_{t-1}+sWY_{t-1}+u_{X,t}. &&
\end{align*}
We draw each element of $G_t$ independently with standard deviation $0.8$. The four behavioural innovations have standard deviation $0.5$. Country intercepts have standard deviation $0.15$ and stay fixed within each replication. All draws are centred independent Gaussians. The accounting row holds exactly. We solve the two current equations jointly by dividing the autonomous part of demand by $1-\beta$.

\pagebreak
We initialise all outcomes at zero, discard the first 30 periods and retain an initial lag plus either 24 or 80 observations per country. We estimate the consumption equation by within 2SLS with $G$ as the excluded instrument and the remaining behavioural equations by within least squares. For each panel length, 500 replications yield estimates of eight coefficients, an impact ratio and two ten-year ratios for an impulse originating in Germany.

The design favours identification. Government consumption contains independent variation and the simulated shocks have no global component. If a cumulative response is difficult to estimate here, interpreting its empirical counterpart requires particular care.

\topic{Improvements with a longer panel}
\begingroup
\setlength{\intextsep}{6pt}\setlength{\textfloatsep}{8pt}
Table~\ref{tab:recovery} compares bias in the coefficients and implied responses across panels with 24 and 80 estimation periods.

\begin{table}[!htbp]\centering\caption{Monte Carlo recovery. MCSE is the simulation standard error of the reported bias. Abroad and total denote ten-year ratios. The numbers 24 and 80 indicate estimation periods.}\label{tab:recovery}\small\setlength{\tabcolsep}{4pt}\renewcommand{\arraystretch}{1.1}\begin{tabular}{@{}lrrrrrrr@{}}\toprule
Target & True & Bias 24 & RMSE 24 & MCSE 24 & Bias 80 & RMSE 80 & MCSE 80\\
\midrule
c & 0.2500 & -0.0223 & 0.0263 & 0.0006 & -0.0067 & 0.0099 & 0.0003\\
beta & 0.3500 & -0.0012 & 0.0125 & 0.0006 & 0.0000 & 0.0065 & 0.0003\\
i & 0.1500 & -0.0463 & 0.0535 & 0.0012 & -0.0131 & 0.0199 & 0.0007\\
l & 0.1200 & 0.0000 & 0.0084 & 0.0004 & 0.0002 & 0.0043 & 0.0002\\
m & 0.1000 & -0.0195 & 0.0319 & 0.0011 & -0.0036 & 0.0143 & 0.0006\\
n & 0.1800 & 0.0031 & 0.0083 & 0.0003 & 0.0012 & 0.0042 & 0.0002\\
x & 0.2000 & -0.0489 & 0.0564 & 0.0013 & -0.0159 & 0.0219 & 0.0007\\
s & 0.1600 & -0.0020 & 0.0208 & 0.0009 & -0.0002 & 0.0106 & 0.0005\\
impact & 1.5385 & -0.0022 & 0.0295 & 0.0013 & 0.0001 & 0.0153 & 0.0007\\
abroad & 1.1669 & -0.1844 & 0.2815 & 0.0095 & -0.0592 & 0.1377 & 0.0056\\
total & 2.8979 & -0.2503 & 0.3570 & 0.0114 & -0.0801 & 0.1679 & 0.0066\\
\bottomrule\end{tabular}
\end{table}

At 24 observations per country, the estimated current income slope is close to its target on average. The mean impact error is $-0.0022$. Yet the ten-year total falls short by about $0.25$ per unit of spending. Several persistence estimates are biased downward. Each affects later paths, so small coefficient errors can accumulate into an economically material difference.

\fig{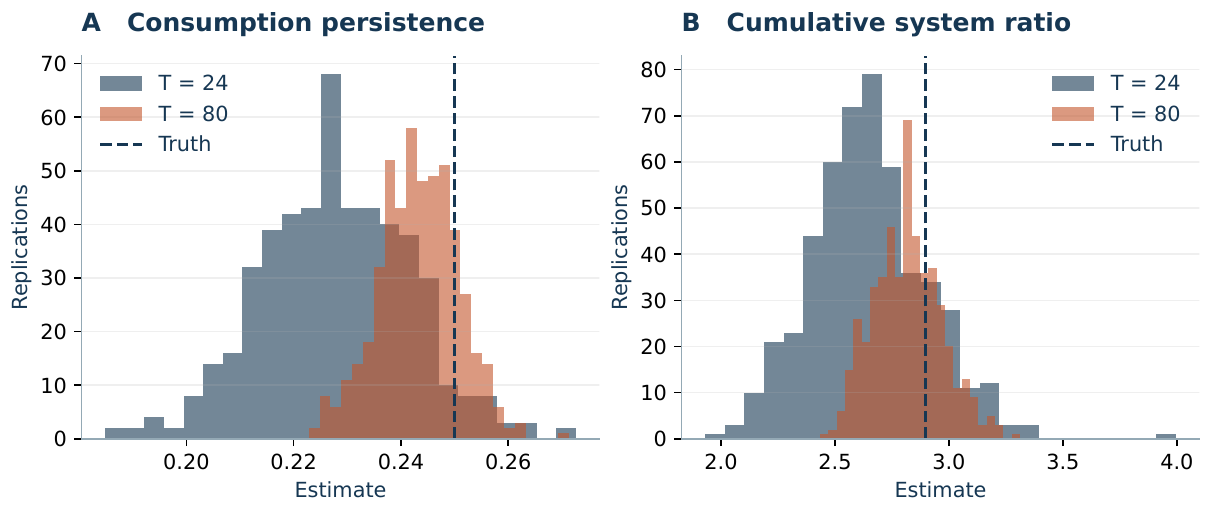}{Sampling distributions at two panel lengths. The vertical line marks the data-generating value. Each histogram contains 500 estimates.}

At 80 dates the total bias falls to $-0.08$. These results concern the simulated design alone.

\clearpage\section[An Illustrative Network-Based Macroeconomic Model]{An Illustrative Network-Based\\Macroeconomic Model}\label{sec:emp}
We now turn from simulated data to an empirical application covering 50 economies. We combine annual national accounts for 1999--2024 from the World Bank's \emph{World Development Indicators} with bilateral trade flows for 1995--1999 from the OECD's \emph{Trade in Value Added} database. We use trade in intermediate products to construct a directed network. For each supplier, we measure exposure to a foreign buyer by the share of its intermediate exports within the sample that goes to that buyer.

We retain the five-equation model introduced in the Monte Carlo experiment (Section~\ref{sec:mc}). An expenditure identity links output to private and government consumption, investment and net exports. Four behavioural equations describe private consumption, investment, imports and exports. The export equation connects the economies by allowing changes in buyers' output to affect their suppliers' exports one year later.

We first construct a balanced panel, introduce a reconciliation term $R_{it}$ to account for discrepancies between reported GDP and its expenditure components, and build the trade network. We then specify the behavioural equations (Section~\ref{sec:emp-system}), estimate the model and assess its forecasting performance. Finally, we simulate a one-year increase in German government consumption to trace its effects on output at home and abroad.

\subsection{From expenditure accounts to a balanced panel}
We retrieve real GDP, household and non-profit consumption, gross capital formation, government final consumption, exports and imports of goods and services from \citet{wdi}. Each series is in constant 2015 US dollars. Government consumption enters the expenditure identity directly and excludes transfers. Gross capital formation includes inventory movements.

The intersection of the available reporting codes and the trade extract contains 82 codes. Requiring all six histories for 1999--2024 leaves 65 countries. Requiring strictly positive levels leaves 64. In particular, the downloaded Indonesian gross capital formation series contains large negative observations in 1999--2006. We retain those values in the source files and exclude the economy from the positive-level sample. This screen is a modelling choice. It does not classify every negative investment observation as a recording error.

We rank the remaining economies by real GDP in 1999 and retain the largest 50. China and Australia, for example, lack complete component histories in this extract. The study therefore describes a subnetwork. The balanced sample simplifies the lag calculation at the cost of selection on subsequent data availability. This is a retrospective exercise using revised data.

Table~\ref{tab:panel-stages} shows how differencing and lagging reduce the estimation sample and how we divide the observations between forecast estimation and evaluation.

\begin{table}[!htbp]
\centering
\caption{Sample periods and country-year observations at each stage of the analysis}
\label{tab:panel-stages}
\small
\begin{tabular}{@{}llr@{}}\toprule
Stage & Years & Country dates \\\midrule
Real levels & 1999--2024 & 1,300 \\
Scaled annual differences & 2000--2024 & 1,250 \\
Behavioural equations after lagging & 2001--2024 & 1,200 \\
Forecast estimation & 2001--2019 & 950 \\
Forecast evaluation & 2020--2024 & 250 \\\bottomrule
\end{tabular}
\end{table}
The network uses information from 1995--1999. No future trade values enter the weights. Appendix~C lists each country and its retained coverage.
\par\endgroup
\topic{Reconciling the national accounts}\label{sec:gdp-normalisation}
Chain linking, valuation and statistical discrepancies can leave a gap
between real GDP and its expenditure components. We retain this gap as
$R_{it}$. Let $V^{\rm lev}_{it}$ denote a reported level and
$s_i=Y^{\rm lev}_{i,2015}$ the country's real GDP in 2015. We define
\[
 V_{it}=100\frac{V^{\rm lev}_{it}-V^{\rm lev}_{i,t-1}}{s_i},\qquad
 R_{it}=Y_{it}-C_{it}-I_{it}-G_{it}-X_{it}+M_{it}.
\]
We estimate all behavioural equations using GDP-normalised first
differences. Conventional growth rates use each variable's own lagged
level as the denominator. Dividing every annual change by the country's
fixed 2015 GDP preserves the additive expenditure identity including $R_{it}$.
For example, if 2015 GDP was USD 200 billion, a USD 2 billion increase
in investment equals one percentage point of 2015 GDP.

\begin{table}[!htbp]\centering\caption{Scaled annual changes over 1,250 observations. The residual $R$ reconciles independently measured real series.}\label{tab:descriptive}\small\setlength{\tabcolsep}{4pt}\renewcommand{\arraystretch}{1.1}\begin{tabular}{@{}lrrrrrrr@{}}\toprule
Series & Mean & SD & Min & Q1 & Median & Q3 & Max\\
\midrule
Y & 2.469 & 3.492 & -32.066 & 1.268 & 2.564 & 4.121 & 22.316\\
C & 1.507 & 2.473 & -27.532 & 0.613 & 1.408 & 2.495 & 13.330\\
I & 0.568 & 2.498 & -24.114 & -0.337 & 0.683 & 1.622 & 32.393\\
G & 0.385 & 0.500 & -2.692 & 0.142 & 0.362 & 0.613 & 5.369\\
X & 1.745 & 4.185 & -31.198 & 0.249 & 1.210 & 2.792 & 35.845\\
M & 1.735 & 4.295 & -43.486 & 0.203 & 1.462 & 2.991 & 46.999\\
R & -0.001 & 0.768 & -6.751 & -0.102 & 0.000 & 0.114 & 9.526\\
\bottomrule\end{tabular}
\end{table}

Table~\ref{tab:descriptive} shows that the residual has a median close to zero. The extremes reach $-6.75$ and $9.53$ points. It would be misleading to assume exact real additivity in the source data. We keep $R$ explicit. It is an accounting adjustment constructed with observed output. We never use it as an excluded instrument. A scenario holds it fixed, so $\delta R=0$. A holdout forecast uses zero as its predicted value.

This treatment avoids assigning the whole discrepancy to investment or consumption. It assumes that the intervention leaves the measurement wedge unchanged. A change in relative prices or deflators could violate that assumption. The fixed scale also gives different implicit weight to a country's earlier and later growth rates as its economy expands.

\topic{Building the demand network}
We use trade in intermediate products to measure how strongly each supplier depends on demand from each of its foreign buyers.

For supplier $i$ and buyer $j$ let $Z_{ij}$ be gross exports of intermediate products over 1995--1999. We use the all-activities bilateral indicator \code{EXGR_INT} from \citet{tiva}, derived by the OECD from its Inter-Country Input-Output tables \citep{icio}. The source publishes the aggregate needed here. We do not reconstruct a sectoral Leontief inverse.

With $\mathcal S$ the selected economies, form
\[
 w_{ij}=\frac{1\{j\in\mathcal S,\ j\ne i\}Z_{ij}}
 {\sum_{k\in\mathcal S,k\ne i}Z_{ik}}.
\]
Sum the annual current-dollar flows before dividing. This gives years with more trade a larger weight than an unweighted mean of annual shares. The ratios are dimensionless.

The diagonal is zero and each row sums to one. The average share of world intermediate exports represented by retained buyers is 81.3 percent, with a range from 50.0 to 94.5 percent. Normalisation reallocates omitted exposure to the retained network. It also removes differences in overall openness. A supplier exporting little can have the same normalised row as a large exporter.

The \emph{effective number of buyers}, $1/\sum_j w_{ij}^2$, measures how evenly a country's exports of intermediate products are distributed among buyers in the sample. It tells us how many buyers with equal shares would give the same degree of concentration as the observed export shares. For example, four buyers with equal shares give a value of four. If one accounts for 70 percent of exports and the other three for 10 percent each, the value falls to $1/(0.7^2+3\times 0.1^2)\simeq 1.92$.

The sample mean is 9.39. Germany retains 88.5 percent of its reported world exports of intermediates and has 15.82 effective buyers. Its largest retained buyer is France. Table~\ref{tab:three-country-weights} illustrates the calculation with three countries and simple hypothetical flows.

\note{Numerical example: from intermediate flows to trade weights.}{%
Consider a simplified input--output matrix for Italy (ITA), Germany
(DEU) and France (FRA). Rows identify suppliers ($i=1\dots,N$) and columns identify
buyers ($j=1\dots,N$). We exclude domestic transactions, so the diagonal is zero.
\par\medskip
\captionsetup{type=table}
\caption{Intermediate sales and trade weights in a three-country network}
\label{tab:three-country-weights}
\centering
\textbf{A. Intermediate sales in millions of euros}\par\smallskip
\begin{tabular}{@{}lrrr|r@{}}
\toprule
Supplier / Buyer & ITA & DEU & FRA & Row total \\
\midrule
ITA & 0 & 60 & 40 & 100 \\
DEU & 30 & 0 & 90 & 120 \\
FRA & 20 & 30 & 0 & 50 \\
\midrule
Column total & 50 & 90 & 130 & 270 \\
\bottomrule
\end{tabular}
\par\medskip
\raggedright
\textbf{1. Read across a row.} Italy sells 60 to Germany and 40 to
France. Its total sales are $60+40=100$.
\par\smallskip
\textbf{2. Read down a column.} Germany buys 60 from Italy and 30
from France. Its total purchases are $60+30=90$.
\par\smallskip
\textbf{3. Divide each entry by its row total.} We want to know
what share of Italy's sales goes to each buyer. We therefore divide
both entries by Italy's total sales of 100.
\[
 w_{\mathrm{ITA,DEU}}=\frac{60}{100}=0.60,\qquad
 w_{\mathrm{ITA,FRA}}=\frac{40}{100}=0.40.
\]
We divide Germany's row by 120 and France's row by 50.
\par\medskip
\centering
\textbf{B. Network weight matrix $W$}\par\smallskip
\begin{tabular}{@{}lrrr|r@{}}
\toprule
Supplier / Buyer & ITA & DEU & FRA & Row total \\
\midrule
ITA & 0.00 & 0.60 & 0.40 & 1.00 \\
DEU & 0.25 & 0.00 & 0.75 & 1.00 \\
FRA & 0.40 & 0.60 & 0.00 & 1.00 \\
\bottomrule
\end{tabular}
\par\medskip
\raggedright
Every row now sums to one. The two directions need not have the same
weight. Germany buys 60 percent of Italy's exports, while Italy buys 25 percent of Germany's exports.}

In the empirical network, we repeat the same calculation using all
49 foreign buyers in each row. With the observed flows for 1995--1999,
the corresponding weights are $w_{\mathrm{ITA,DEU}}=0.1663$ and
$w_{\mathrm{DEU,ITA}}=0.1032$.

\topic{Inspecting the network before fitting}
Before estimating spillovers, we examine whether suppliers rely on a few large buyers or spread their sales across many markets.

\fig{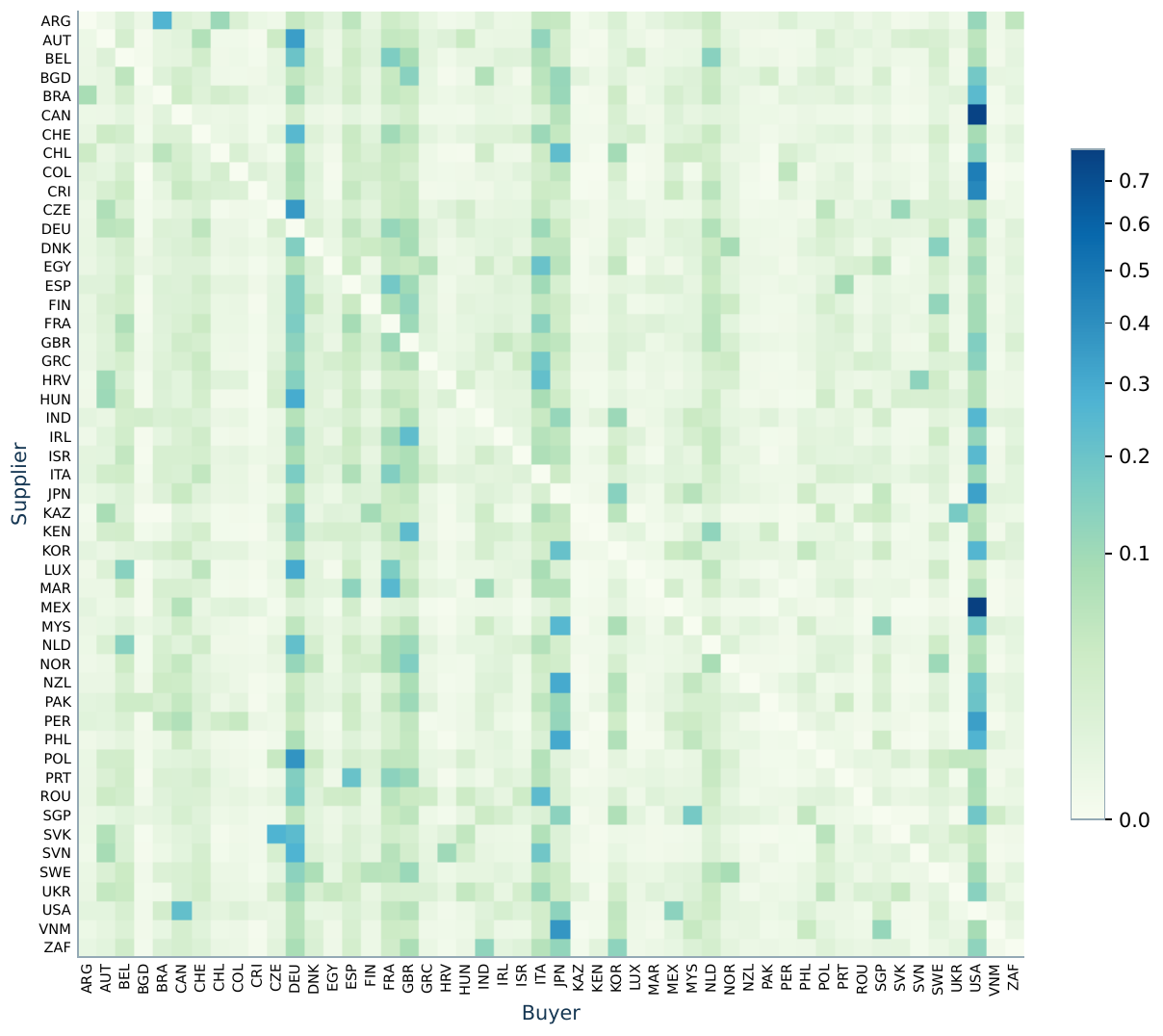}{Intermediate export shares, 1995--1999. Rows are suppliers and columns are buyers. Dark cells indicate high exposure. A power scale makes small shares visible. Neither regional aggregates nor world totals enter the denominator.}

The vertical concentrations reveal buyers that matter to many suppliers. A concentrated row describes dependence on a few markets. An influential column requires an additional calculation because production changes at receiving countries are measured in different units of real output.

The row-normalised matrix has a unit eigenvalue. That statement concerns the network alone. Dynamic stability depends on how strongly equations load on it, on domestic memory and on feedback through the contemporaneous system. Treating the largest eigenvalue of $W$ as the system's persistence coefficient would ignore all three.

\topic{Choosing the behavioural restrictions}\label{sec:emp-system}
We now specify which expenditure components respond to current income, which adjust with a lag and where foreign demand enters the system. We denote country intercepts by $a_{ki}$ and the investment slope by $i_1$.

As defined in Section~\ref{sec:gdp-normalisation}, all current and lagged
macroeconomic variables in the system below are annual first differences
expressed in percentage points of each country's 2015 GDP.
\begin{align}
 Y_{it}&=C_{it}+I_{it}-M_{it}+X_{it}+G_{it}+R_{it}, \label{eq:identity}\\
 C_{it}&=a_{Ci}+c C_{i,t-1}+\beta Y_{it}+u_{Cit},\\
 I_{it}&=a_{Ii}+i_1 I_{i,t-1}+lY_{i,t-1}+u_{Iit},\\
 M_{it}&=a_{Mi}+m M_{i,t-1}+nY_{i,t-1}+u_{Mit},\\
 X_{it}&=a_{Xi}+x X_{i,t-1}+s\sum_jw_{ij}Y_{j,t-1}+u_{Xit}.
\end{align}
The first line imposes the reconciled identity. Domestic demand and consumption interact within the year. Investment responds to the previous change in activity, an accelerator mechanism. Imports react with a lag and subtract from domestic expenditure. The export equation lets foreign activity reach the supplier after one year.

Table~\ref{tab:equation-roles} distinguishes the five outcomes determined
within the system from the inputs taken as given. The role of a variable
depends on the equation. Government consumption $G_{it}$ enters the output
identity directly but serves as an excluded instrument in the private
consumption equation.

\begin{table}[!htbp]
\centering
\caption{Regressors, instruments and estimation methods by equation in the baseline model}
\label{tab:equation-roles}
\small
\setlength{\tabcolsep}{4pt}
\renewcommand{\arraystretch}{1.2}
\begin{tabular}{@{}lccccc@{}}
\toprule
\shortstack{Endogenous\\outcome} &
\shortstack{Current\\endogenous\\regressors} &
\shortstack{External\\inputs} &
\shortstack{Lagged\\regressors} &
\shortstack{Excluded\\instrument} &
\shortstack{Estimation\\method} \\
\midrule
$Y_{it}$ & $C_{it},I_{it},M_{it},X_{it}$ & $G_{it},R_{it}$ & --- & --- & Imposed \\
$C_{it}$ & $Y_{it}$ & --- & $C_{i,t-1}$ & $G_{it}$ & Within 2SLS \\
$I_{it}$ & --- & --- & $I_{i,t-1},Y_{i,t-1}$ & --- & Within OLS \\
$M_{it}$ & --- & --- & $M_{i,t-1},Y_{i,t-1}$ & --- & Within OLS \\
$X_{it}$ & --- & --- & $X_{i,t-1},(WY_{t-1})_i$ & --- & Within OLS \\
\bottomrule
\end{tabular}
\end{table}

The output identity has fixed coefficients and requires no instruments.
We treat $G_{it}$ as an exogenous policy input in the baseline model.
The reconciliation term $R_{it}$ is calculated from the accounts and
held fixed in the simulation. We never use it as an instrument.

For private consumption, the first stage of within two-stage least
squares (2SLS) projects $Y_{it}$ on $C_{i,t-1}$ and $G_{it}$ after
removing country means. Lagged consumption is an included instrument.
The exclusion restriction requires government consumption to affect
private consumption only through current income, conditional on the
controls. Instrument validity also requires $G_{it}$ to be orthogonal
to the transformed consumption error.

For investment, imports and exports, we use within ordinary least
squares (OLS). The lagged regressors serve as their own instruments
in the moment conditions. This is an estimation assumption, and
demeaning can induce correlation between lagged outcomes and the
transformed error in short panels.

These restrictions determine the impact pattern before estimation. Neither investment nor imports nor exports respond on impact. With the variable order $(Y,C,I,M,X)$ the response to a unit increase in $G$ is
\[
 v=\frac{1}{1-\beta}(1,\beta,0,0,0)' .
\]
An alternative allowing immediate import leakage would change the impact multiplier. The present value is conditional on delayed leakage. The foreign coefficient $s$ is estimated without a sign restriction. A demand interpretation would ordinarily suggest a positive sign. A negative slope calls for examination of common cycles and of the imposed delay.

\note{Keep the system parsimonious.}{One lag and a single trade matrix make the first possible date of each pathway transparent. Interest rates, exchange rates, taxes, forward-looking expectations and monetary policy responses remain outside this illustration.}

\topic{Following the accounting feedback visually}
The diagram traces how government purchases enter the expenditure identity and affect private consumption through income. It also shows which direct link the instrument restriction rules out.

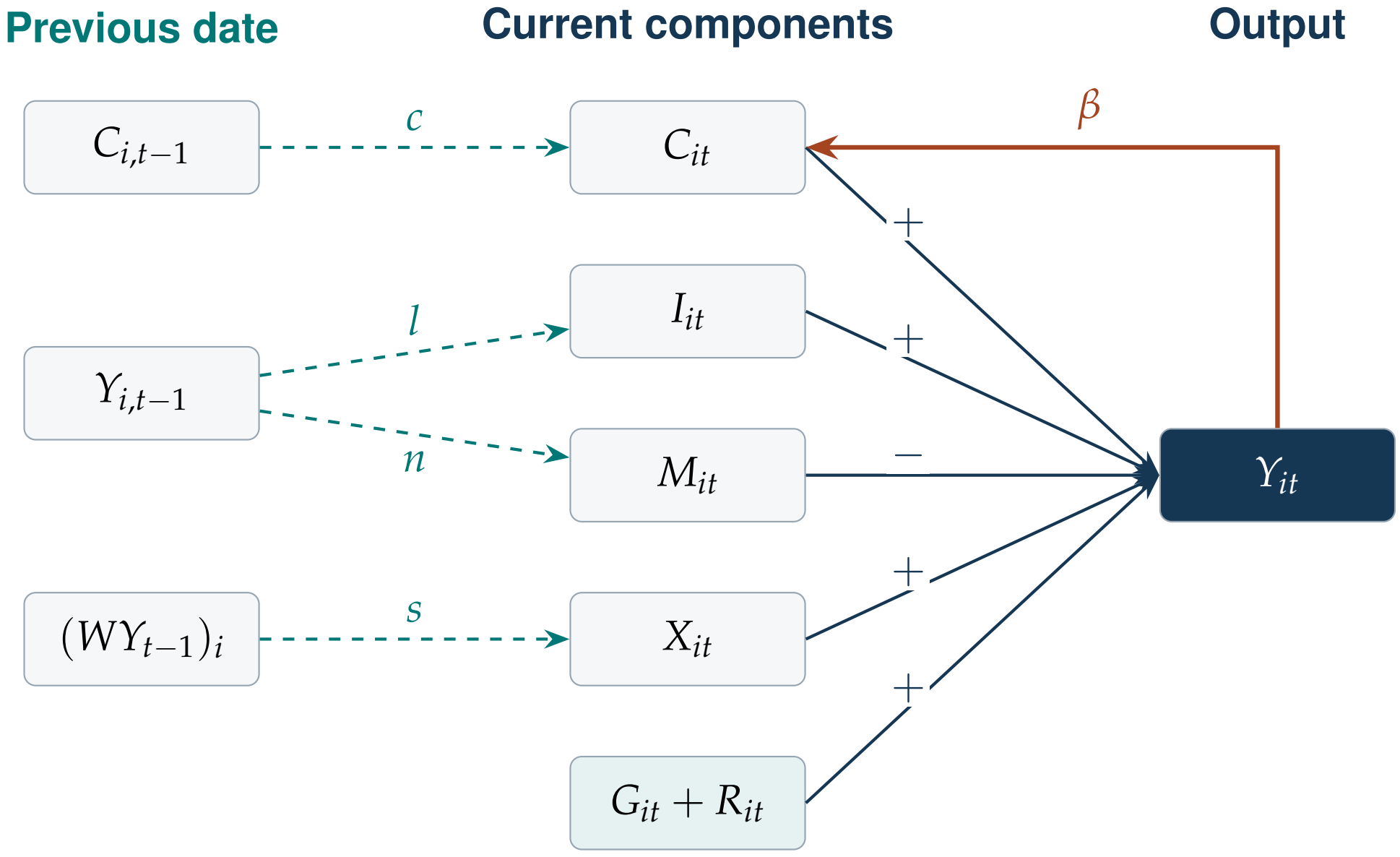
\begin{figure}[!ht]
\centering
\begin{tikzpicture}[x=1cm,y=1cm,>=Stealth,font=\small,
 box/.style={draw=navy!45,fill=navy!4,rounded corners=3pt,minimum width=2.15cm,minimum height=.85cm},
 now/.style={navy,->,thick},lag/.style={sea,dashed,->,thick}]
\node[font=\sffamily\bfseries,text=sea] at (0,1.1){Previous date};
\node[font=\sffamily\bfseries,text=navy] at (5,1.1){Current components};
\node[font=\sffamily\bfseries,text=navy] at (10.4,1.1){Output};
\node[box] (c0) at (0,0){$C_{i,t-1}$};
\node[box] (y0) at (0,-2.25){$Y_{i,t-1}$};
\node[box] (w) at (0,-4.5){$(WY_{t-1})_i$};
\foreach \v/\r in {C/0,I/1,M/2,X/3}{
\node[box] (\v) at (5,-1.5*\r){$\v_{it}$};}
\node[box,fill=sea!10] (G) at (5,-6){$G_{it}+R_{it}$};
\node[box,fill=navy,text=white] (Y) at (10.4,-3){$Y_{it}$};
\draw[lag] (c0)--node[above]{$c$}(C);
\draw[lag] (y0)--node[above]{$l$}(I);
\draw[lag] (y0)--node[below]{$n$}(M);
\draw[lag] (w)--node[above]{$s$}(X);
\foreach \v/\sg in {C/+,I/+,M/-,X/+,G/+}{
\draw[now] (\v.east)--node[pos=.29,above,fill=white,inner sep=1pt]{$\sg$}(Y.west);}
\draw[->,rust,very thick] (Y.north) |- node[pos=.7,above]{$\beta$}(C.east);
\end{tikzpicture}
\caption{Dashed links cross dates. Solid links operate within a date. The return arrow closes the consumption--income loop. Own lags of investment, imports and exports, fixed effects and disturbances are suppressed for clarity.}
\end{figure}

Start at the bottom of the middle column. A current purchase enters output once. Feeding the implied income into private consumption changes the contemporaneous solution. The red link and the consumption entry in expenditure are solved together. Following the dashed export link requires waiting for the next observation.

This drawing also explains an exclusion restriction. A direct arrow from government purchases to private consumption, bypassing output, would invalidate the proposed instrument in the consumption equation. The missing arrow is an economic assumption that should be defended independently of first-stage strength.

The reconciliation term shares the accounting entry with government consumption. It records a measurement discrepancy, so it remains fixed in the policy exercise. The two inputs have identical reduced loadings but entirely different experimental meanings.

\parttitle{Estimates and model assessment}
We assess identification, residual dependence and stability before comparing forecasts over the final five years.

\subsection{Reading the instrument diagnostics first}
\begingroup
\setlength{\intextsep}{6pt}\setlength{\textfloatsep}{8pt}
Table~\ref{tab:estimates} reports two-sided tests of individual coefficients
in Panel A. Panel B tests whether both slopes in each equation are jointly
zero, excluding country intercepts. For the income first stage, this joint
test includes lagged consumption as well as government consumption.

\begin{table}[!htbp]\centering\caption{Within estimates and joint Wald tests. L1 denotes one lag. Country and year clustering use 50 and 24 clusters, respectively.}\label{tab:estimates}\small\setlength{\tabcolsep}{4pt}\renewcommand{\arraystretch}{1.1}\begin{tabular}{@{}llrrrrr@{}}\toprule
\multicolumn{7}{@{}l}{\textbf{A. Individual coefficients}}\\
 & & & \multicolumn{2}{c}{Country clusters} & \multicolumn{2}{c}{Year clusters}\\
\cmidrule(lr){4-5}\cmidrule(lr){6-7}
Equation & Term & Slope & SE & $p$-value & SE & $p$-value\\\midrule
First stage & C L1 & -0.045 & 0.043 & 0.300 & 0.194 & 0.818\\
First stage & G & 1.064 & 0.745 & 0.160 & 0.837 & 0.217\\
C & C L1 & 0.098 & 0.021 & $<0.001$ & 0.077 & 0.215\\
C & Y & 0.362 & 0.360 & 0.319 & 0.383 & 0.354\\
I & I L1 & -0.094 & 0.047 & 0.051 & 0.088 & 0.297\\
I & Y L1 & 0.015 & 0.053 & 0.773 & 0.118 & 0.898\\
M & M L1 & -0.144 & 0.044 & 0.002 & 0.093 & 0.136\\
M & Y L1 & 0.103 & 0.087 & 0.239 & 0.191 & 0.593\\
X & X L1 & 0.079 & 0.046 & 0.090 & 0.096 & 0.417\\
X & WY L1 & -0.247 & 0.082 & 0.004 & 0.232 & 0.298\\
\midrule\multicolumn{7}{@{}l}{\textbf{B. Joint test of both slopes in each equation}}\\
\multicolumn{3}{@{}l}{Equation} & $F_{2,49}$ & $p$-value & $F_{2,23}$ & $p$-value\\\midrule
\multicolumn{3}{@{}l}{First stage} & 2.368 & 0.104 & 1.015 & 0.378\\
\multicolumn{3}{@{}l}{C} & 11.321 & $<0.001$ & 1.451 & 0.255\\
\multicolumn{3}{@{}l}{I} & 4.632 & 0.014 & 1.431 & 0.260\\
\multicolumn{3}{@{}l}{M} & 24.656 & $<0.001$ & 1.210 & 0.316\\
\multicolumn{3}{@{}l}{X} & 5.218 & 0.009 & 0.793 & 0.464\\
\bottomrule\end{tabular}
\end{table}

The first-stage coefficient on $G$ is 1.064. The usual homoskedastic exclusion statistic from the package is $F=29.52$. With country clustering the corresponding one-restriction Wald statistic falls to 2.04. With year clustering it falls to 1.61. The pooled figure gives a misleading impression of precision. The year-clustered Anderson--Rubin type calculation accepts slopes up to 0.689 and from 1.522 upwards at the nominal five percent level. Even the economically conventional range $[0,1)$ retains substantial uncertainty.

At the 5 percent level, the joint tests in Panel B reject the null for all
four behavioural equations with country clustering and for none with year
clustering. These tests use approximate $F$ distributions. The results for
consumption require particular caution because weak instruments can distort
Wald inference.

The estimated consumption slope of 0.362 produces an impact ratio of 1.567. This number is a transformation of a weakly identified slope. The export coefficient of $-0.247$ has a year-clustered standard error of 0.232. Its sign contradicts the simplest lagged demand story. Strong synchronous trade cycles followed by reversals could produce such an association.

The accelerator coefficient is small and the import coefficient is positive. Both are imprecise. No behavioural slope in the table has a year-clustered two-sided $p$ value below 0.10. A numerical scenario remains useful for understanding the model. The sample provides little support for a precise policy recommendation.
\par\endgroup

\topic{Distinguishing residual dependence from instability}
\begingroup\setlength{\intextsep}{6pt}\setlength{\textfloatsep}{8pt}
We examine shared disturbances in the residuals (Table~\ref{tab:diagnostics}) and assess whether shocks decay over time using the transition matrix.

\begin{table}[!htbp]\centering\caption{Structural residual diagnostics. The first row describes the income first stage. Pair mean averages correlations across distinct country pairs. Lag correlation pools adjacent observations within countries.}\label{tab:diagnostics}\small\setlength{\tabcolsep}{4pt}\renewcommand{\arraystretch}{1.1}\begin{tabular}{@{}lrrrrr@{}}\toprule
Equation & Rows & Within $R^2$ & RMSE & Lag correlation & Pair mean\\
\midrule
first & 1200 & 0.025 & 3.268 & 0.044 & 0.571\\
C & 1200 & 0.593 & 1.495 & -0.006 & 0.280\\
I & 1200 & 0.007 & 2.485 & -0.017 & 0.362\\
M & 1200 & 0.012 & 4.077 & -0.023 & 0.575\\
X & 1200 & 0.015 & 3.710 & -0.023 & 0.510\\
\bottomrule\end{tabular}
\end{table}

The consumption equation accounts for 59.3 percent of within variation using actual income. It does not follow that consumption is predictable one year ahead. Actual income already contains consumption through the accounting identity. The within fit of investment, imports and exports is below two percent. Near-zero pooled serial correlations coexist with sizeable cross-country dependence. In particular the mean pair correlation is about 0.51 for exports and 0.58 for imports.

The condition number of $B$ in the Euclidean norm is 9.77. At the point estimates a numerical inverse is well defined. The 250-dimensional full transition has radius 0.4874. With only domestic transitions the radius is 0.2695, and with only network transitions it is 0.3878. All three are below one, so the limiting sums exist. Table~\ref{tab:diagnostic-summary} relates these checks to the instrument and residual diagnostics.

\begin{table}[!htbp]
\centering
\caption{Model diagnostics and their implications for simulation}
\label{tab:diagnostic-summary}
\small
\begin{tabular}{@{}lll@{}}\toprule
Question & Evidence & Consequence \\\midrule
Unique current solution? & $1-\hat\beta=0.638$ & Solve the system \\
Decaying response? & $\rho(H)=0.487$ & Compute limiting sums \\
Precise income slope? & Clustered Wald $=1.61$ & Examine weak IV \\
Independent countries? & Export pair mean $=0.51$ & Examine year effects \\
\bottomrule\end{tabular}
\end{table}

Conditional propagation uses all these fitted slopes together. The fact that the full radius exceeds each restricted radius illustrates how network and domestic transitions can reinforce one another. The signs of annual responses can still alternate. A spectral radius measures asymptotic decay, not the sign of a particular entry.

\par\endgroup
\topic{Evaluating forecast accuracy on a five-year holdout}
Can the model predict annual changes in GDP more accurately than a simple
rule based on each country's past experience? We estimate the equations
using data through 2019 and set aside the last five years, 2020--2024,
to compare predictions with what actually happened in the 50 economies. Figure~\ref{fig:forecast} shows the results for GDP. In Panel A, each
line represents a different way of making a forecast. Each point measures
the size of the forecast errors across the 50 countries in that year, whether the predictions were too high or too low.
\emph{The lower the point, the more accurate the forecasts.} We have:

\begin{itemize}
\item \textit{Static model (blue squares).} To predict 2021, we use the
outcomes actually observed in 2020. Each year we update the model with
the latest observations for all countries.

\item \textit{Dynamic model (orange circles).} To predict 2021, we use the
model's own predictions for 2020. We repeat this procedure through 2024.
The two model forecasts coincide in 2020 because both start from the
same observations for 2019.

\item \textit{Historical mean (green triangles).} For each country, we
calculate its average annual GDP change over 2000--2019 and use that
same value as its forecast in each of the five years.
\end{itemize}

\noindent
Both model forecasts use observed government consumption and set the accounting discrepancy $R$ to zero. They are therefore conditional on knowing the path of government consumption.

How can we read the two panels together? In Panel B, the blue
line shows the average GDP change across the 50 countries each year.
The shaded band covers the middle half of the observed country values,
from the 25th to the 75th percentile. A point below zero means that
GDP fell on average. A wider band means that countries experienced
more varied changes.

Table~\ref{tab:forecast} combines the five years. We square each error,
average the squares across 250 country-year observations and take the
square root. This gives the root mean squared error (RMSE). Panel A
uses the same calculation for the 50 countries in each year separately.

\clearpage
\fig{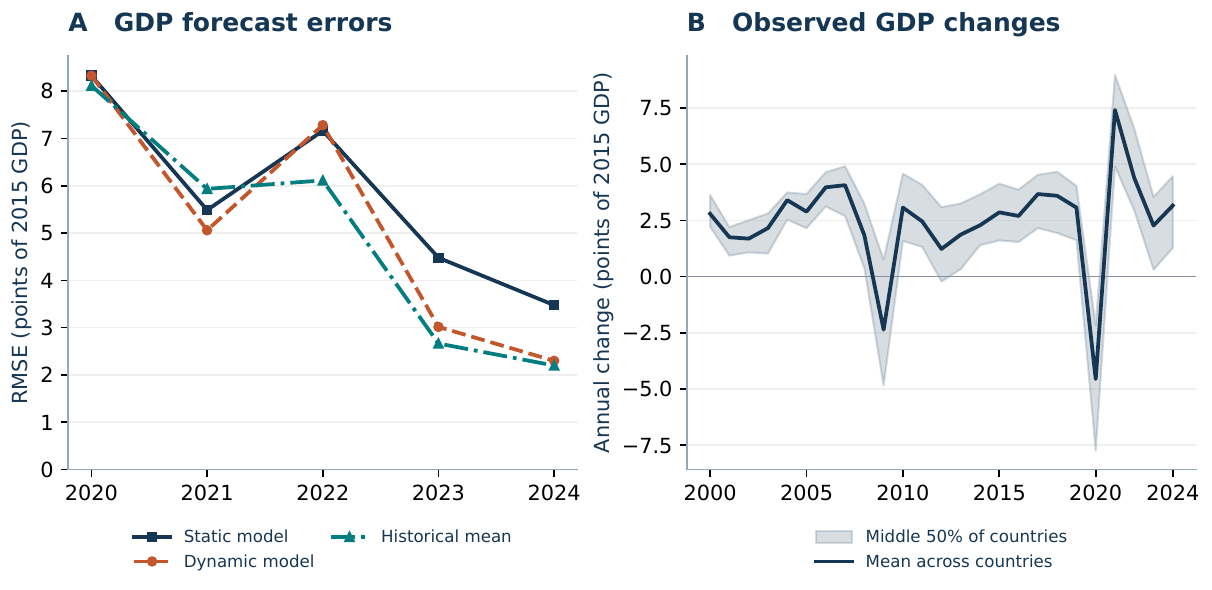}{GDP forecast errors (left) and actual changes in GDP (right), in percentage points of each country's 2015 GDP.}

\note{The green pattern is not horizontal.}{Each country's historical
mean stays fixed throughout 2020--2024. The green line in Panel A plots
the annual root mean squared error (RMSE) of these forecasts across
the 50 countries. As observed GDP changes vary from year to year,
so do their deviations from the fixed forecasts.}

\textbf{Reading the graph for 2021.} Panel B shows a rebound after the
sharp fall in 2020. In Panel A, the orange circle lies below the blue
square and the green triangle. The dynamic forecast was the most accurate
that year, with an error of 5.06 points, compared with 5.49 for the static
forecast and 5.93 for the historical mean.

\begin{table}[!htbp]\centering\caption{Forecast RMSE over 2020--2024. Errors are measured in percentage points of each country's 2015 GDP.}\label{tab:forecast}\small\setlength{\tabcolsep}{4pt}\renewcommand{\arraystretch}{1.1}\begin{tabular}{@{}lrrrrr@{}}\toprule
Method & C & I & M & X & Y\\
\midrule
Static & 4.429 & 3.830 & 6.193 & 5.915 & 6.046\\
Dynamic & 4.102 & 3.397 & 5.794 & 5.956 & 5.697\\
Historical mean & 3.914 & 3.342 & 5.730 & 5.983 & 5.483\\
\bottomrule\end{tabular}
\end{table}

For GDP (column $Y$), the dynamic model improves on the static model
over the five years (5.70 versus 6.05). The historical mean performs
best overall (5.48), even though the dynamic model was more accurate
in 2021. This comparison covers a short, unusual period and uses a
sample of countries selected retrospectively.

\parttitle{Counterfactual simulation and shock propagation}\label{sec:results}
One of the main uses of the model is to ask how output would have
evolved under a different policy. We compare the observed path with a
counterfactual path generated by changing one policy input while holding
initial conditions, other inputs and historical innovations fixed.
The gap between the two paths measures the model's response to the shock.

We illustrate this approach with a one-year increase in German government
consumption. Over ten years, we trace the effects on trading partners
and separate domestic persistence from feedback through foreign suppliers.
We compare cumulative output gains or losses with the cost of the intervention,
then repeat the exercise for each of the 50 economies.

\subsection{Expressing a one-year intervention in first differences}
We raise German government consumption in 2015 by one percent of that
year's GDP (that is, by USD 3,433.04 billion at 2015 prices). The additional
USD 34.33 billion amounts to 5.11 percent of observed government
consumption (USD 672.30 billion). From 2016 onwards, spending follows
its observed path again.

Why does a one-year intervention require two entries in the model?
Section~\ref{sec:gdp-normalisation} defines government consumption in
first differences. We therefore need to distinguish the extra amount
spent in a given year from the change in that amount since the previous
year.

Let $d_t$ denote the gap between counterfactual and observed spending
levels, expressed in percentage points of Germany's 2015 GDP. The input
to the model is $\delta G_t=d_t-d_{t-1}$. The spending gap is zero
in 2014, one point in 2015 and zero again from 2016 onwards. Hence
\begin{align*}
 2015:\quad \delta G_{2015}&=1-0=+1
   &&\text{(extra spending begins)},\\
 2016:\quad \delta G_{2016}&=0-1=-1
   &&\text{(extra spending ends)},\\
 2017:\quad \delta G_{2017}&=0-0=0
   &&\text{(spending stays on its observed path)}.
\end{align*}

\note{What does $-1$ mean in 2016?}{The minus sign removes the
extra USD 34.33 billion added in 2015. Spending in 2016 is exactly
what it was in the observed data. If we entered $+1$ in 2015 and
zero in every subsequent year, spending would remain USD 34.33 billion
above the observed path every year.}

\subsection{Reading the annual output response}
Each row of Table~\ref{tab:germany} covers one year, from $h=0$ (2015)
to $h=9$ (2024). We sum GDP gaps across countries without averaging them.

\begin{table}[!htbp]\centering\caption{Annual GDP gaps following a one-year increase in German government consumption, at 2015 prices.}\label{tab:germany}\small\setlength{\tabcolsep}{4pt}\renewcommand{\arraystretch}{1.1}\begin{tabular}{@{}lrrrrrrrr@{}}\toprule
 & \multicolumn{5}{c}{By mechanism (USD billion)} & \multicolumn{3}{c}{By destination (per USD)}\\
\cmidrule(lr){2-6}\cmidrule(lr){7-9}
$h$ & Input & Local & Network & Mixed & Total & Own & Foreign & System\\
\midrule
0 & 53.804 & 0.000 & 0.000 & 0.000 & 53.804 & 1.567 & 0.000 & 1.567\\
1 & 0.000 & -4.427 & -28.433 & 0.000 & -32.859 & -0.129 & -0.828 & -0.957\\
2 & 0.000 & 1.790 & 11.946 & 2.432 & 16.169 & 0.091 & 0.380 & 0.471\\
3 & 0.000 & -0.404 & -4.905 & -2.954 & -8.263 & -0.025 & -0.215 & -0.241\\
4 & 0.000 & 0.120 & 1.941 & 2.078 & 4.140 & 0.012 & 0.108 & 0.121\\
5 & 0.000 & -0.031 & -0.764 & -1.275 & -2.070 & -0.005 & -0.055 & -0.060\\
6 & 0.000 & 0.009 & 0.298 & 0.718 & 1.025 & 0.002 & 0.027 & 0.030\\
7 & 0.000 & -0.002 & -0.116 & -0.387 & -0.506 & -0.001 & -0.014 & -0.015\\
8 & 0.000 & 0.001 & 0.045 & 0.203 & 0.249 & 0.001 & 0.007 & 0.007\\
9 & 0.000 & 0.000 & -0.018 & -0.104 & -0.122 & 0.000 & -0.003 & -0.004\\
\bottomrule\end{tabular}
\end{table}

The first four columns after $h$ sum each mechanism's contribution across
all 50 economies. \emph{Input} includes within-year income and consumption
feedback. \emph{Local} uses only domestic lags, \emph{Network} only trade
links, and \emph{Mixed} both. Their sum gives \emph{Total}.

Let $L_{ih}$ denote counterfactual GDP minus observed GDP in country $i$
at horizon $h$, and let $D$ denote the one-year German outlay ($D\simeq 34.33$),
both in billions of 2015 US dollars. With $o=\mathrm{DEU}$,
\[
\begin{aligned}
 \mathrm{Total}_h &= \sum_{i=1}^{50} L_{ih}, &
 \mathrm{Own}_h &= \frac{L_{oh}}{D},\\
 \mathrm{Foreign}_h &= \frac{\sum_{i\ne o} L_{ih}}{D}, &
 \mathrm{System}_h &= \frac{\mathrm{Total}_h}{D}
 = \mathrm{Own}_h+\mathrm{Foreign}_h.
\end{aligned}
\]
In 2015 ($h=0$), consumption feedback raises Germany's GDP gain to
USD 53.804 billion, or $53.804/34.33\simeq 1.567$ per dollar spent.

In 2016 ($h=1$), the $-1$ entry closes the spending gap, so \emph{Input}
is zero. Per dollar spent in 2015, the GDP gap is $-0.129$ in Germany
and $-0.828$ across the other 49 economies, giving $-0.957$ overall.

\topic{Reading an annual gap and a cumulative ratio}
We compare the output gained or lost in each year with the amount accumulated since the intervention began. Both measures use the same one-year outlay as their denominator.

\fig{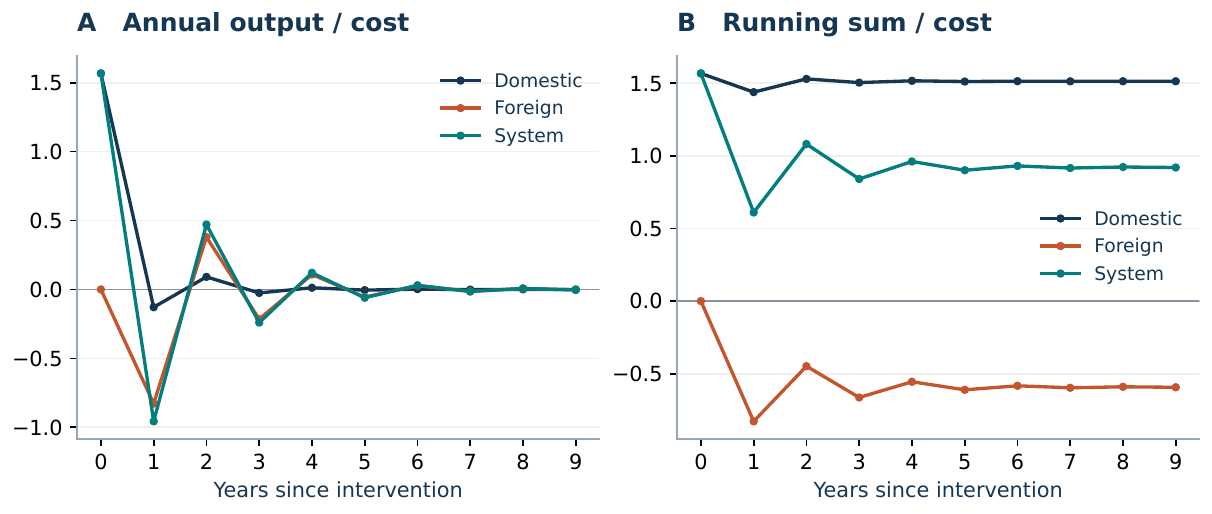}{German intervention. Each point in the left panel divides a single year's GDP level difference by the one-year outlay. The right panel adds those points through the indicated date.}

The foreign response begins a year after the intervention. The negative fitted export slope produces an aggregate foreign gap of $-0.828$ per unit of German spending in that year. The sign reverses at the next horizon. Part of the reversal is the product of two negative network responses. Domestic memory and the import and investment equations modify the result.

The domestic ratio accumulates to 1.513 over ten years. The foreign ratio is $-0.593$. Their sum is 0.919 after allowing for rounding. The limiting sum computed from the inverse is 0.921. The difference of about 0.0012 is a useful check on the ten-year truncation at the reference parameters.

A limiting cumulative ratio near 0.92 is compatible with a final annual gap close to zero. Once the intervention ends, a stable system in differences integrates the positive and negative inputs into a decaying level impulse. The area under that level impulse can remain sizeable.

\note{Economic interpretation.}{These figures describe the arithmetic of a fitted conditional system. Weak first-stage evidence, common shocks and a fragile network slope prevent interpreting the negative foreign component as a demonstrated cost imposed on trading partners.}

\topic{Separating returns from domestic memory}
How much of Germany's ten-year output response would remain if the shock could never cross a border? Table~\ref{tab:partition} separates paths confined to Germany from those that leave and return.

\begin{table}[!htbp]\centering\caption{Ten-year output differences by route and location in billions of constant dollars. Input includes contemporaneous feedback. The local column contains strictly positive domestic lag paths.}\label{tab:partition}\small\setlength{\tabcolsep}{4pt}\renewcommand{\arraystretch}{1.1}\begin{tabular}{@{}lrrrrr@{}}\toprule
Location & Input & Local & Network & Mixed & Sum\\
\midrule
foreign & 0.000 & 0.000 & -21.098 & 0.723 & -20.375\\
own & 53.804 & -2.945 & 1.092 & -0.011 & 51.939\\
\bottomrule\end{tabular}
\end{table}

The domestic total of USD 51.94 billion contains a pure network return of USD 1.09 billion and a mixed return of about $-0.01$ billion. Removing the network therefore changes the domestic total even though Germany has zero weight on itself. The two-step German return weight $(W^2)_{oo}$ is 0.1654. The positive return at two steps reflects the square of a negative fitted slope.

\fig{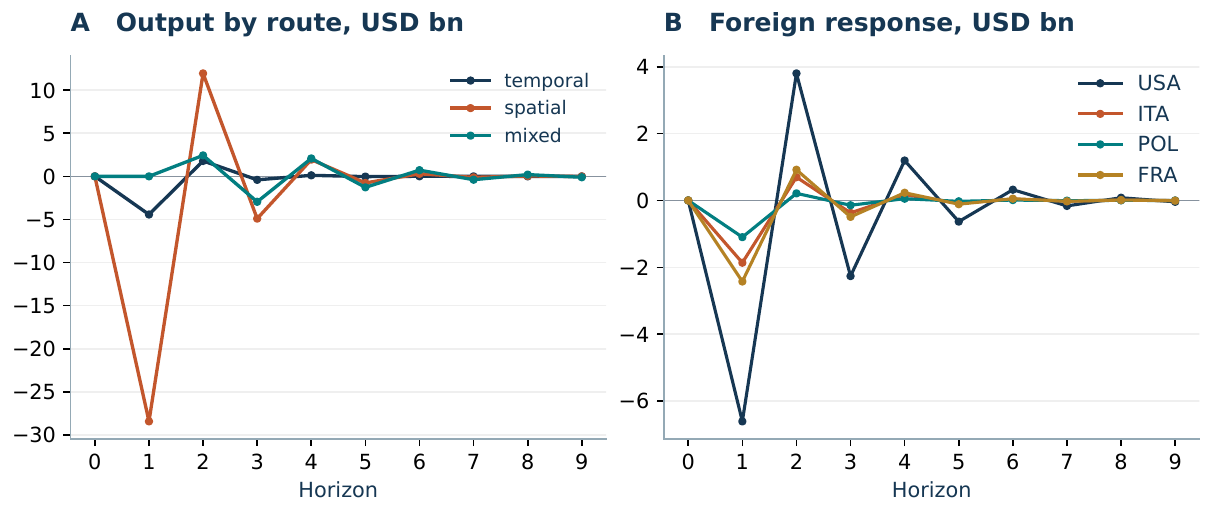}{Left, contributions after one or more lag transitions, summed across all destinations. Right, selected partners' annual GDP gaps. The input is omitted from the left panel to make the later routes easier to see.}

The foreign total combines $-21.10$ billion through pure network paths and $+0.72$ billion through mixed paths. Their different signs are economically informative. Reporting each as a percentage of a small net total can create unstable shares. Signed dollar contributions add exactly and remain interpretable when cancellation is strong.

\topic{Comparing destinations}
We compare trading partners in dollars and as a percentage of their own GDP to distinguish the size of the output gap from its importance to the receiving economy.

\begin{table}[!htbp]\centering\caption{Eight most negative dollar gaps at horizon one, including the origin. The percentage uses each destination's observed 2016 GDP. The weight is the destination's exposure to Germany. The last column sums level gaps over all ten years.}\label{tab:partners}\small\setlength{\tabcolsep}{4pt}\renewcommand{\arraystretch}{1.1}\begin{tabular}{@{}lrrrr@{}}\toprule
Destination & USD bn & GDP (pct.) & Weight & Ten years (bn)\\
\midrule
USA & -6.6071 & -0.0355 & 0.0594 & -4.3080\\
DEU & -4.4267 & -0.1261 & 0.0000 & 51.9395\\
FRA & -2.4229 & -0.0984 & 0.1632 & -1.8438\\
GBR & -2.3965 & -0.0796 & 0.1338 & -1.7645\\
JPN & -2.0074 & -0.0440 & 0.0728 & -1.4080\\
ITA & -1.8620 & -0.0996 & 0.1663 & -1.4214\\
POL & -1.0975 & -0.2219 & 0.3762 & -0.9936\\
ESP & -1.0963 & -0.0883 & 0.1496 & -0.8126\\
\bottomrule\end{tabular}
\end{table}

The United States has the largest absolute foreign decline at horizon one in this calculation. Its exposure is only 0.0594. Poland's exposure is 0.3762, over six times as large, yet its dollar gap is much smaller. The Polish percentage response has larger magnitude because the denominator is smaller. A ranking by dollar amounts answers a different question from a ranking by percentage changes.

For any foreign destination $i$, the first response has a particularly simple form. Write $o$ for Germany and $b=(1-\hat\beta)^{-1}$. The first increase in German scaled GDP is $b$. Foreign exports then respond by $\hat s w_{io}b$, and domestic contemporaneous feedback at the destination multiplies this once more by $b$. Thus
\[
 L_{i1}=\frac{s_i}{100}\hat s w_{io} b^2,\qquad i\ne o .
\]
This formula provides a direct audit of the first column of foreign effects. It also clarifies why the US response can dominate a dollar aggregation. The domestic observation in Table~\ref{tab:partners} instead receives lagged local feedback at this date.

\note{The response in Italy.}{Using Italy's weight of 0.1663 and its 2015 GDP yields about $-1.86$ billion. Dividing by observed Italian GDP in 2016 gives approximately $-0.10$ percent.}

\topic{Changing the country of origin}
We repeat the spending experiment in each of the 50 economies to see how the location of the intervention changes the distribution of output effects.

\fig{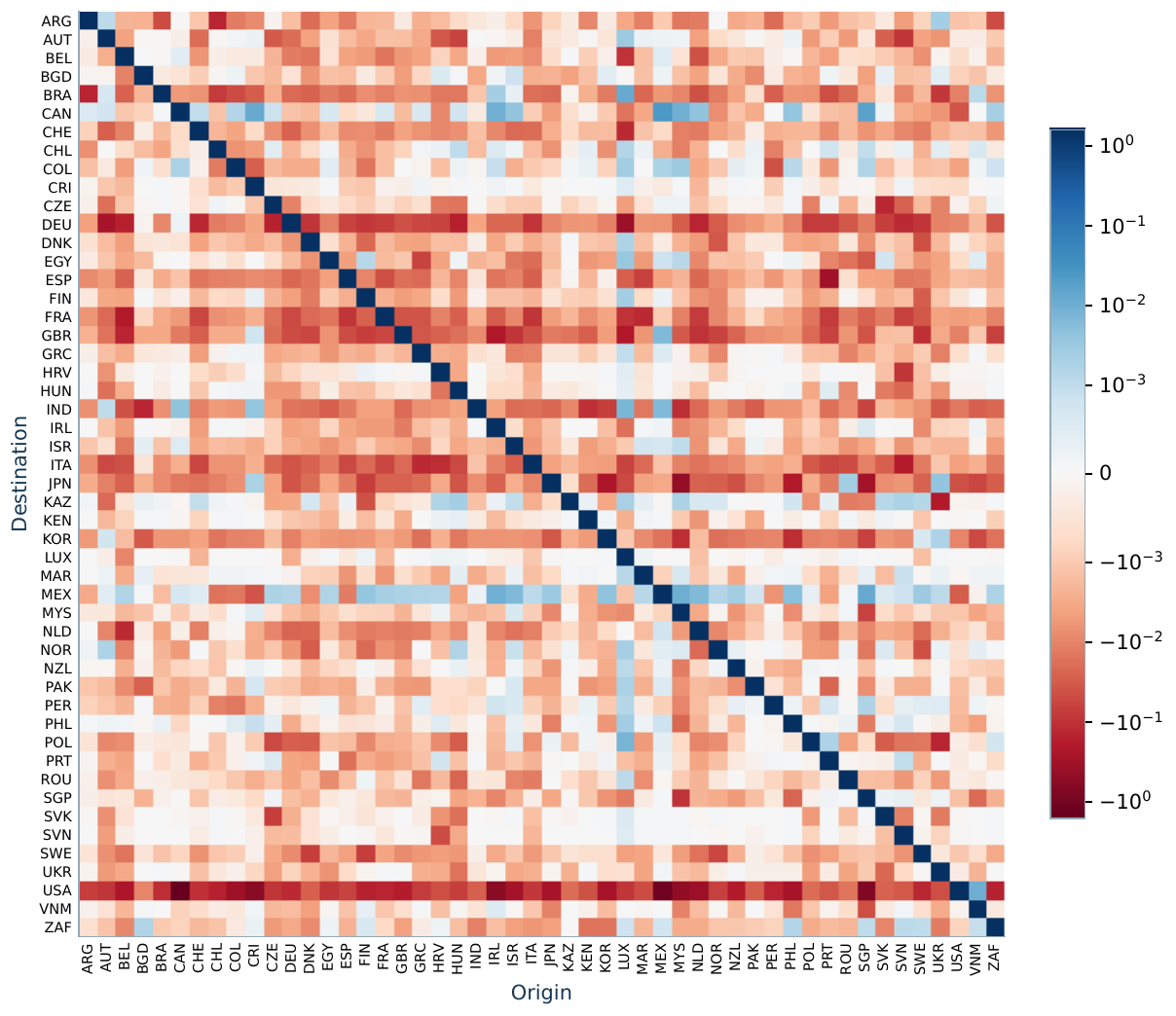}{Cumulative output in each destination per unit of additional spending in the origin, over ten years. Blue indicates positive responses and red negative ones. The symmetric logarithmic scale is linear near zero. Each column represents a separate experiment.}

Every origin receives an increase of one percent of its own 2015 GDP. The denominator therefore varies across columns. The diagonal records domestic effects. Summing off-diagonal entries down a column gives the foreign component for that programme. A row sum would combine experiments with different costs. To simulate a joint programme in dollars, first multiply each column by its own cost.

\topic{Explaining variation across origins}
We examine whether economies with stronger two-way trade links experience larger changes in their domestic response when the network is included.

\fig{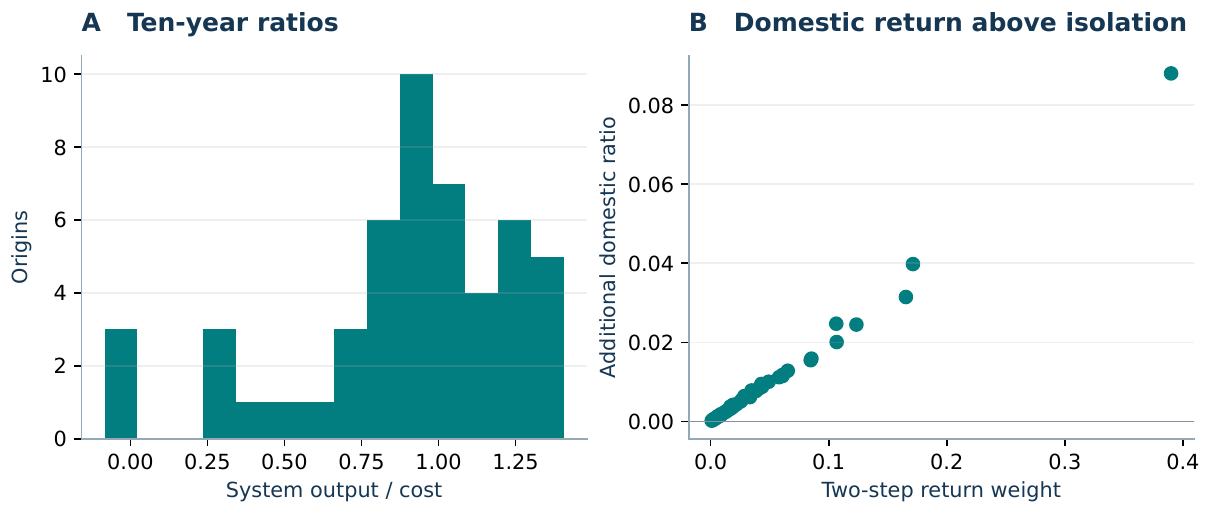}{Left, the distribution of ten-year system ratios over 50 origins. Right, domestic gains relative to the network-off calculation against the diagonal of $W^2$. The slope reflects the estimated specification and the chosen weights.}

The average domestic ratio is 1.490. The average foreign ratio is $-0.599$, leaving 0.891 for the system. The median system ratio is 0.952. The dispersion is driven mainly by foreign responses. The domestic standard deviation is 0.014 and the foreign standard deviation is 0.366.

The end points illustrate why a ranking needs context. Canada's simulated total is $-0.084$, while Kazakhstan's is 1.407. The fixed domestic parameters produce the same impact ratio. Differences accumulate through network exposure and destination-to-origin GDP scales. A small input relative to large partners can generate a large ratio when the model responds to scaled activity rather than bilateral dollar demand.

The network-off experiment gives a domestic ratio of 1.4815 at every origin. Subtracting it leaves the domestic network contribution. A large two-step return weight predicts a larger early return because two negative network coefficients multiply to a positive number. Higher-order paths explain why the full difference need not be exactly proportional to the diagonal of $W^2$.

The spread of ratios is a property of a pooled model applied to a heterogeneous network. It should not be used to rank the efficiency of national fiscal policies. Appendix~C gives the country accounts so readers can trace the source of each total.

\parttitle{Uncertainty and sensitivity}
We examine how the German results depend on sampling uncertainty, modelling choices and individual years.

\subsection{How far can the response move?}
\begingroup
\setlength{\intextsep}{6pt}\setlength{\textfloatsep}{8pt}
We begin by estimating uncertainty around the annual response for a given specification.

\fig{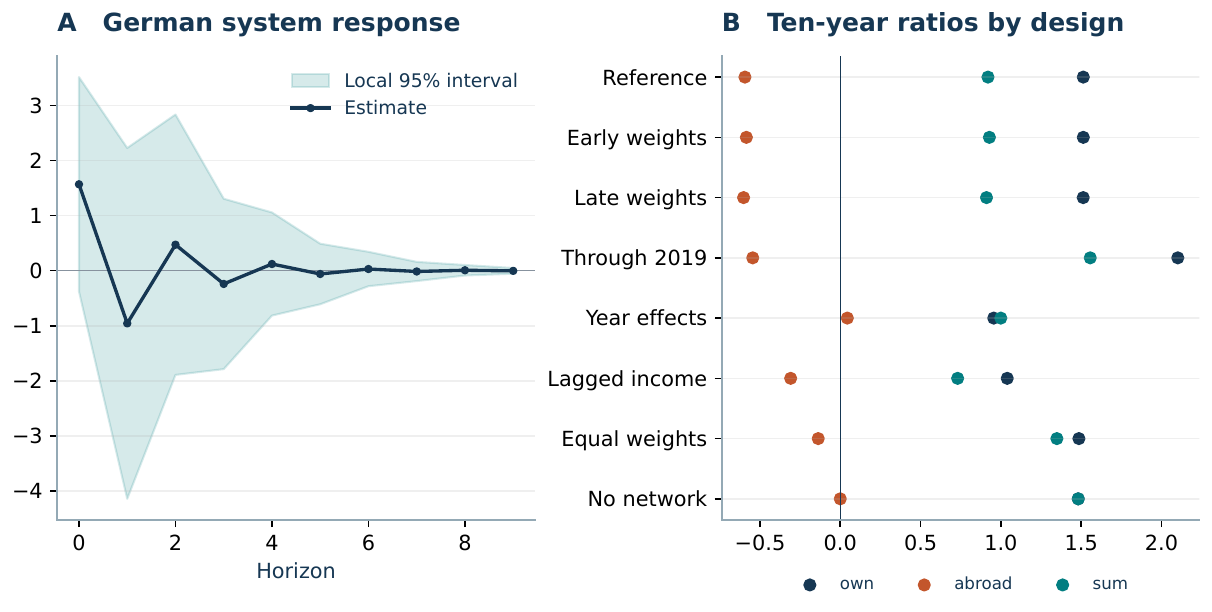}{Pointwise year-clustered delta intervals for the annual system response and ten-year components across specifications. The bands are local sensitivity summaries conditional on the fitted design.}

We differentiate the complete response, including the contemporaneous inverse, with respect to the eight estimated slopes. Scores for the same year are kept together across all four equations. The resulting local interval for the ten-year foreign ratio is $[-2.86,1.67]$. The corresponding domestic interval is $[-0.89,3.92]$. Their covariance matters. Adding marginal interval endpoints would overstate the uncertainty of the sum in this example.

\pagebreak
The local interval for the total is $[0.30,1.54]$. It conditions on the scale, the network and the exclusion restrictions. It also linearises a nonlinear transformation of a weakly identified slope. It cannot establish a positive causal multiplier. The unbounded acceptance set for the consumption slope is a more direct warning about relying on local precision.

\note{Practical reporting.}{Release the component estimates, the joint calculation and the sensitivity designs together. A compact interval around a sum can hide large uncertainty in its allocation across countries.}
\par\endgroup

\topic{Robustness}
Table~\ref{tab:robust} shows how trade weights, sample dates and behavioural assumptions affect the sign and size of spillovers.

\begin{table}[!htbp]\centering\caption{Alternative German experiments. Early weights use 1995--1997 and late weights 1998--1999. The final row switches off the network while retaining the fitted export coefficient. Own, foreign and system are ten-year ratios.}\label{tab:robust}\small\setlength{\tabcolsep}{4pt}\renewcommand{\arraystretch}{1.1}\begin{tabular}{@{}lrrrrrr@{}}\toprule
Design & $s$ & Radius & Impact & Own & Foreign & System\\
\midrule
Reference & -0.247 & 0.487 & 1.567 & 1.513 & -0.593 & 0.919\\
Early weights & -0.247 & 0.487 & 1.567 & 1.513 & -0.585 & 0.928\\
Late weights & -0.246 & 0.486 & 1.567 & 1.512 & -0.602 & 0.910\\
Through 2019 & -0.104 & 0.504 & 1.980 & 2.101 & -0.545 & 1.556\\
Year effects & 0.032 & 0.229 & 1.052 & 0.955 & 0.044 & 0.999\\
Lagged income & -0.247 & 0.263 & 1.000 & 1.039 & -0.309 & 0.731\\
Equal weights & -0.277 & 0.521 & 1.567 & 1.486 & -0.137 & 1.348\\
No network & -0.247 & 0.269 & 1.567 & 1.481 & 0.000 & 1.481\\
\bottomrule\end{tabular}
\end{table}

The two subperiod networks deliver total ratios between 0.91 and 0.93. Replacing trade shares by equal weights changes the ratio to 1.35. This comparison separates modest changes to the period of measurement from a substantive change in the network's economic content. The equal-weight design assigns every other country the same exposure.

Estimating only through 2019 raises the total to 1.56. Replacing contemporaneous income with lagged income in the consumption equation fixes the impact at one and lowers the total to 0.73. This alternative removes the need for the current-income instrument but changes the timing assumption.

The most revealing comparison adds year effects to the behavioural equations. The export slope changes from $-0.247$ to $+0.032$. The foreign ratio moves from $-0.593$ to $+0.044$. The latter estimate uses relative changes across countries after common annual movements are removed. A positive estimate close to zero gives little support to a strong transmission claim in either direction.

Holding the export slope fixed and setting $W=0$ isolates what the links contribute to the existing model. It removes both foreign effects and domestic returns. This mechanical exercise also shows why the change in the system total differs from its foreign component.

\topic{Locating the influential years}
We omit one year at a time to see whether a few common episodes account for the estimated relationships across countries.

\fig{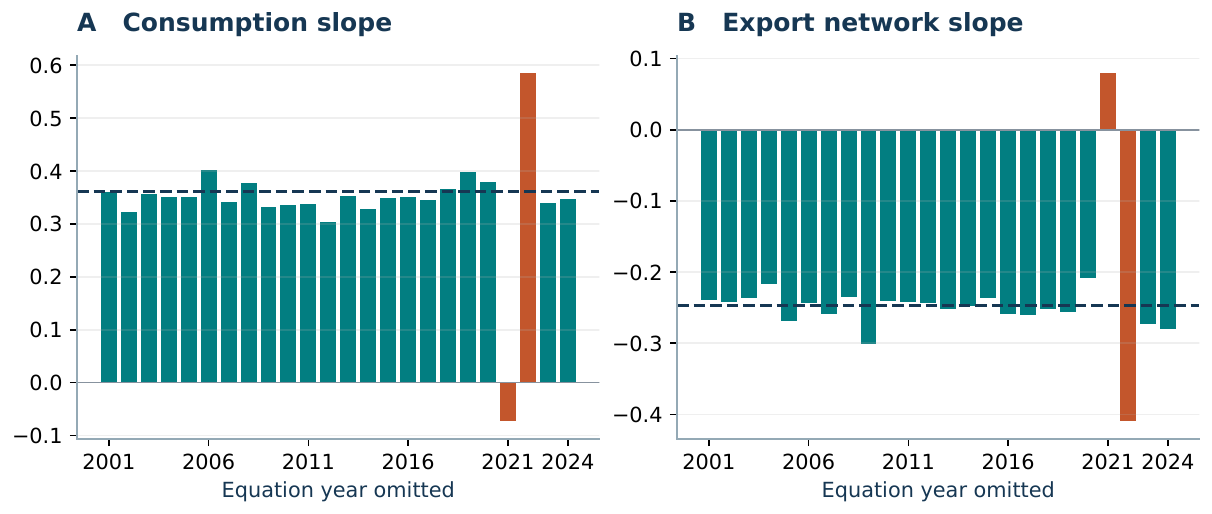}{Leave-one-year-out slopes. Each bar removes one equation year after lags have been constructed. Dashed lines mark the full-sample estimates. The 2021 and 2022 omissions are highlighted.}

Dropping the 2021 equation rows moves the consumption slope from 0.362 to $-0.073$ and the export slope from $-0.247$ to $+0.079$. Dropping 2022 instead gives 0.585 and $-0.410$. In the first case the impact ratio falls to 0.932. In the second it rises to 2.408. The observations around the international rebound carry disproportionate identifying variation.

An omission removes one set of dependent observations and their contemporaneous regressors. The same calendar year's values can still appear as lags at the next date. Removing those lags as well would test a different perturbation. Deleting a year before shifting the panel could accidentally link observations two years apart.

A single lag of foreign demand can partly capture a synchronous reversal in trade. Common time effects, influential years and delayed imports all matter for the apparent multiplier. Moving to a richer fiscal application would require credible fiscal innovations, alternative contemporaneous trade timing and a treatment of common shocks. Those are economic design choices, separate from the additive path calculation.

\parttitle{Conclusions}
This paper examines how shocks propagate when outcomes are jointly determined within each panel unit and linked across units over time. A central finding is that the location of a response alone tells us little about the route it has taken. Even when an economy has no direct link to itself in the network, part of its response to a domestic shock can reflect feedback from abroad.

We combine a structural specification of contemporaneous relationships with separate lag structures for domestic and network effects. The resulting recursions measure the contribution of each transmission mechanism for every origin and destination. Because these contributions add up at each horizon, we can trace an annual output gap back to the initial intervention, domestic persistence, network transmission and the interaction of the two propagation mechanisms.

The Monte Carlo results illustrate why the horizon matters for estimation. With 24 estimation periods, the average bias in the impact ratio is only $-0.002$, while the ten-year output response falls short of its true value by about $0.25$ per unit of spending. With 80 periods the latter bias falls to $-0.08$. Small errors in estimated persistence can therefore have substantial consequences for cumulative responses.

The application to 50 economies illustrates both the value and the limits of the approach. Over 2020--2024, dynamic GDP forecasts improve on static forecasts, but the historical mean yields the smallest overall forecast error. In the German fiscal simulation, feedback through foreign suppliers accounts for about USD 1.08 billion of the USD 51.94 billion cumulative domestic output gain. The estimated foreign response changes sign when we include year effects. Weak evidence for the income instrument also limits the causal interpretation of the fiscal experiment.

The accompanying Python package, \texttt{DynamicPanelSEM}, and replication scripts implement the analysis from estimation through simulation. Appendix~D describes how to adapt the code to other panels. For example, a study of regional labour markets could link employment and wage equations through commuting flows. The choice of network, the timing of adjustment and the identifying restrictions would then reflect the institutions and economic mechanisms of that setting.

\clearpage
\phantomsection\addcontentsline{toc}{section}{References}
\begingroup\small\setlength{\bibsep}{3pt}\bibliographystyle{plainnat}\bibliography{references}\endgroup
\appendix
\parttitle{Mathematical foundations}
This appendix derives the response to a prescribed intervention and proves that the path decomposition accounts for the entire response. It also establishes when cumulative effects converge and how they vary with the coefficients.

\subsection{Existence and the difference equation}
We begin by stating the conditions under which a given history and input sequence determine a unique trajectory.

Fix $N,K,L\ge1$ and finite $D\ge0$. Assume the coefficients in \eqref{eq:struct} are constant across units and dates, $B$ has full rank, $W$ is fixed, and the inputs and disturbances are given. All network and domestic autoregressive lags have positive integer length. No sign restriction is imposed. These assumptions suffice for finite-horizon propagation. Stability is invoked separately.

\begin{prop}[Unique conditional path]
Given $L$ initial states and the relevant input history, the system has a unique path over every finite horizon. For two paths differing only in inputs, \eqref{eq:forced} holds.
\end{prop}
\begin{proof}
At the first date after the initial history, the right side of \eqref{eq:struct} is known for every unit. The contemporaneous coefficient of the stacked state is $I_N\otimes B$, whose inverse is $I_N\otimes B^{-1}$. Premultiplying uses the mixed-product rule
\[
 (I_N\otimes B^{-1})(W\otimes C_\ell)=W\otimes(B^{-1}C_\ell).
\]
The domestic and input terms follow by replacing $W$ by $I_N$. Thus every current state is uniquely determined. Shift the history forward and iterate. Subtract the stacked solutions. Their intercepts and transformed disturbances cancel. Equal histories imply zero pre-intervention differences, which truncates the lag sum as in \eqref{eq:forced}.
\end{proof}

The proof also identifies the boundary of the classification. If a term $W\otimes C_0$ were allowed at date zero, the relevant inverse would be $(I_N\otimes B-W\otimes C_0)^{-1}$. It can have nonzero off-diagonal blocks. Even a geographically local input could then spread to other countries before any lag transition. Calling every off-diagonal effect a positive-length path would be invalid in that model.

\topic{The ordered expansion}
We expand the recursion into a sum over all sequences of lags that reach a given horizon. The order of the steps matters because the transition matrices need not commute.

Let $\mathcal C_h$ be the set of ordered compositions $(\ell_1,\dots,\ell_m)$ of $h$ with $1\le\ell_j\le L$. The first entry denotes the earliest step. At zero take the empty composition and assign its product the identity.

\begin{thm}[Horizon kernels]
For every $h\ge0$,
\[
 K_h=\sum_{\mathcal C_h}H_{\ell_m}\cdots H_{\ell_1},
 \qquad r_h=\sum_{j=0}^h K_{h-j}q_j.
\]
\end{thm}
\begin{proof}
For zero, the identity maps $q_0$ to itself. For $h>0$, partition the compositions by their last length $\ell$. Removing that length leaves precisely the compositions of $h-\ell$. Each corresponding product is multiplied on the left by $H_\ell$. Summing gives the kernel recursion, proving the first assertion by induction. Substituting earlier convolutions into \eqref{eq:forced} gives
\[
 r_h=q_h+\sum_{j=0}^{h-1}
 \left(\sum_{\ell=1}^{\min(L,h-j)}H_\ell K_{h-j-\ell}\right)q_j .
\]
The bracket is $K_{h-j}$ and $q_h=K_0 q_h$. All sums are finite.
\end{proof}

For example, with $L=2$,
\[
 K_3=H_1^3+H_1H_2+H_2H_1,
\]
\[
 K_4=H_1^4+H_1^2H_2+H_1H_2H_1+H_2H_1^2+H_2^2.
\]
The two products involving one lag-two step at date three can act on very different outcome combinations. Treating compositions as unordered partitions loses that information. The recurrence needs only $L$ previous kernels when streaming responses.

\topic{A disjoint partition of the path set}
We show that the contributions of domestic, network and mixed paths can be computed recursively without enumerating individual paths.

For each composition replace each transition by either $T_{\ell_j}$ or $P_{\ell_j}$. A labelled path includes both its lag sequence and its transition types. Equal numerical products from different labelled paths count separately. Write $K^T_h,K^P_h,K^M_h$ for the sums over nonempty paths using only domestic, only network or both types.

\begin{thm}[Additive mechanism account]
For $h>0$, $K_h=K^T_h+K^P_h+K^M_h$. For an arbitrary forcing sequence put $t_h=\sum_{j<h}K^T_{h-j}q_j$ and define $p_h,m_h$ analogously. With negative indices set to zero,
\begin{align*}
 t_h&=\sum_\ell T_\ell(q_{h-\ell}+t_{h-\ell}),\\
 p_h&=\sum_\ell P_\ell(q_{h-\ell}+p_{h-\ell}),\\
 m_h&=\sum_\ell\{T_\ell(p_{h-\ell}+m_{h-\ell})
                  +P_\ell(t_{h-\ell}+m_{h-\ell})\},\\
 r_h&=q_h+t_h+p_h+m_h .
\end{align*}
\end{thm}
\begin{proof}
Distribute the sums $T_\ell+P_\ell$ in each ordered product. Every nonempty labelled sequence belongs to exactly one class. For a terminal domestic step a pure domestic path has either an empty or a domestic prefix. A mixed path ending in that step has a pure network or mixed prefix. Interchanging the types gives the other cases. Group terms by the length of their terminal step and then by the input date. The only omitted sequences are the empty products, whose contribution is $q_h$.
\end{proof}

The proof is combinatorial. It requires neither commutation nor nonnegative entries. If several paths cancel, the net contribution of their class can be zero despite the existence of links. No probability interpretation is implied by the word path.

\topic{Location and mechanism commute}
We establish why selecting an origin and a destination gives the same result whether we do so before or after grouping paths by mechanism.

Let $E_i=e_i\otimes I_K$ embed a country vector in the stack. For any global operator $D$ write $D_{ij}=E_i'DE_j$. For one outcome and a prescribed local input vector $v$, define the scalar block map $\mathcal L_{ij}(D)=e_k'D_{ij}v$.

\begin{prop}[Block factorisation]
Consider one labelled path with $a$ network transitions and within-block matrices $Q_j\in\{F_{\ell_j},S_{\ell_j}\}$. Its global product is
\[
 W^a\otimes(Q_m\cdots Q_1).
\]
Consequently a purely temporal path cannot reach a foreign destination. A path with $a>0$ can return to $i$ only if $(W^a)_{ii}\ne0$.
\end{prop}
\begin{proof}
Each country factor is either $I_N$ or $W$. Apply the Kronecker mixed-product rule successively, retaining the order of the outcome factors. Multiplying the country factors leaves $W^a$ with $W^0=I_N$. Taking the relevant block proves both restrictions. A nonzero country weight is only necessary because the outcome product can vanish.
\end{proof}

\begin{prop}[Compatible accounts]
Applying the direct, indirect or total map after summing mechanisms gives the same answer as applying it inside each class and summing the results. The statement extends to deterministic destination scales and time sums with fixed weights.
\end{prop}
\begin{proof}
Each $\mathcal L_{ij}$ is linear. Diagonal extraction, summation off the diagonal, predetermined rescaling and summation over dates are also linear. Composition preserves linearity. Apply these maps to the preceding theorem and distribute over its four terms.
\end{proof}

A ratio with a fixed common denominator preserves the result. A ratio with a separate estimated denominator for every mechanism generally fails. This is one reason the same origin cost is used throughout the fiscal account.

\topic{Stability and infinite sums}
The companion representation lets us determine when a shock dies out and derive the sum of its effects over all horizons.

Let $n=NK$. Write $J=[I_n,0,\dots,0]$, and let $\mathcal H$ have top row $(H_1,\dots,H_L)$ and identity blocks immediately below the diagonal, with other lower blocks zero.

\begin{thm}[Stable response]
The stacked state difference converges to zero for every initial history under zero subsequent forcing if and only if $\rho(\mathcal H)<1$. Under this condition
\[
 K_h=J\mathcal H^hJ',\qquad
 \sum_{h\ge0}K_h=J(I-\mathcal H)^{-1}J'
 =\left(I_n-\sum_{\ell=1}^L H_\ell\right)^{-1}.
\]
\end{thm}
\begin{proof}
Stack the difference and its $L-1$ lags. The resulting first-order recursion has transition $\mathcal H$ and input $J'q_h$. An initial impulse thus gives the first identity. A finite square matrix has powers tending to zero precisely when every eigenvalue lies inside the unit disc. Indeed, Jordan-block entries are bounded by polynomials times decaying exponentials in the stable case, while an eigenvector of modulus at least one prevents convergence in the other case. The real and imaginary parts suffice for real histories. Stability gives absolute summability and the matrix geometric series. Summing the original kernel recursion yields
\[
 \left(I_n-\sum_\ell H_\ell\right)\sum_{h\ge0}K_h=I_n .
\]
A square matrix with a right inverse is invertible.
\end{proof}

Let $A,A_T,A_P$ denote these infinite sums for full, temporal and spatial systems. When all three are stable, their cumulative accounts for a unit initial state are $I_n$, $A_T-I_n$, $A_P-I_n$ and $A-A_T-A_P+I_n$. Each restricted companion retains its shift identities. If a restricted system is unstable, finite decompositions remain exact but separate infinite class sums may be undefined.

\topic{Pulse conversion and parameter sensitivity}
We first translate a one-period intervention in levels into a response in a model of changes. We then derive how the response varies with the model parameters.

\begin{prop}[One-period level programme]
For $q_h=v(1\{h=0\}-1\{h=1\})$, the integrated change through $h$ is $K_hv$. With stable dynamics its limit is zero and its accumulated value is $(I-\sum_\ell H_\ell)^{-1}v$. Both results allow a fixed linear measurement map.
\end{prop}
\begin{proof}
The convolution has exactly two terms, $K_hv-K_{h-1}v$. Summation telescopes, including at zero because $K_{-1}=0$. Apply the stability theorem and premultiply by the measurement map. For a delayed input repeat the argument for each dated impact separately.
\end{proof}

For differentiation let dots denote perturbations in any parameter direction. Differentiating $BF_\ell=A_\ell$ and $BG_d=\Gamma_d$ gives
\[
 \dot F_\ell=B^{-1}(\dot A_\ell-\dot B F_\ell),\qquad
 \dot G_d=B^{-1}(\dot\Gamma_d-\dot B G_d).
\]
An identical rule holds for $S_\ell$. At fixed $W$, $\dot H_\ell=I_N\otimes\dot F_\ell+W\otimes\dot S_\ell$. For a changing network add $\dot W\otimes S_\ell$. The response derivative satisfies
\[
 \dot r_h=\dot q_h+\sum_\ell(\dot H_\ell r_{h-\ell}+H_\ell\dot r_{h-\ell}).
\]
This follows from the ordinary product rule and zero derivatives of the equal prehistories. In the stable case differentiation of the inverse gives $\dot A=A(\sum_\ell\dot H_\ell)A$ for the full infinite sum $A$. Near singularity this derivative can be large.

The application uses symmetric numerical differences at step $10^{-6}$ on a separate scalar-equation implementation. Recomputing the simultaneous solution for each perturbation includes the derivative of the impact loading. Holding that loading fixed would understate the channels through which $\beta$ affects the path.

\parttitle{Econometric details and diagnostic calculations}
This appendix connects the estimated behavioural equations to the matrices used in the simulation. It also details the calculations behind the instrument diagnostics, uncertainty intervals and Monte Carlo comparisons.

\subsection{The fitted structural matrices}
We make the ordering of variables explicit so that each estimated coefficient can be traced to its position in the structural system.

For the five-equation specification put the inputs in the order $(G,R)$ and outcomes in the order $(Y,C,I,M,X)$. The structural matrices are
\[
 B=\begin{pmatrix}
 1&-1&-1&1&-1\\
 -\beta&1&0&0&0\\
 0&0&1&0&0\\0&0&0&1&0\\0&0&0&0&1
 \end{pmatrix},\quad
 A_1=\begin{pmatrix}
 0&0&0&0&0\\0&c&0&0&0\\l&0&i_1&0&0\\n&0&0&m&0\\0&0&0&0&x
 \end{pmatrix}.
\]
Here $C_1=s e_5 e_1'$ and $\Gamma_0=e_1(1,1)$. Expanding the determinant gives $1-\beta$. For $b=1/(1-\beta)$, the first row of $F_1$ is $b(l-n,c,i_1,-m,x)$, and the first row of $S_1$ is $(bs,0,0,0,0)$. Thus holding lagged output fixed while changing its composition can affect the response. A univariate GDP equation cannot in general reproduce the five-dimensional recursion.

The accounting residual appears on the right to reconcile observed series. Its current value would mechanically reveal information about the outcome. Its coefficient is imposed and its path is unchanged between scenarios. Behavioural equations exclude it. These restrictions prevent a tautological fitted identity from being reported as a successful estimated regression.

For training, define the within transform of a column $v$ by $\tilde v_{it}=v_{it}-T_i^{-1}\sum_{s\in\mathcal T_i}v_{is}$. For the year-effects sensitivity, first subtract the date mean of every completed column, including the weighted lag. In a balanced panel applying both transforms is equivalent to removing both sets of indicators. Under this specification the intercepts are irrelevant for path differences. We use only the one-way fit for level forecasts.

\topic{Moment rank and a cluster sandwich}
We use the estimating moments to check identification and to calculate standard errors that allow observations within a cluster to be correlated.

For a just-identified equation let $x_{it},z_{it}$ denote transformed regressors and instruments. The consumption equation uses $x_{it}=(C_{i,t-1},Y_{it})'$ and $z_{it}=(C_{i,t-1},G_{it})'$. The other estimated equations have $z=x$. Define $Q=\sum z_{it}x_{it}'$.

\begin{prop}[Moment solution]
If $Q$ is square and nonsingular the sample moment equation has the unique solution $\hat\theta=Q^{-1}\sum z_{it}y_{it}$. If $Q/n$ converges in probability to a nonsingular matrix and $n^{-1}\sum z_{it}u_{it}$ converges to zero, the estimator converges in probability to the structural parameter.
\end{prop}
\begin{proof}
Collect terms in $\sum z_{it}(y_{it}-x_{it}'\hat\theta)=0$. Subtracting the structural parameter gives $(Q/n)^{-1}\sum z_{it}u_{it}/n$. Continuity of inversion at a nonsingular limit establishes the claim.
\end{proof}
The assumptions of this elementary result are substantive. In a short dynamic panel the second convergence can fail after demeaning. No fixed-$T$ consistency claim is inferred from sample rank.

For cluster $g$ of $J_c$ clusters, define
\[
 a_g=\sqrt{J_c/(J_c-1)}\ Q^{-1}\sum_{it\in g}z_{it}\hat u_{it}.
\]
Stack the four equations' vectors for the same cluster to form $a_g^*$. The covariance estimate is $\sum_g a_g^*a_g^{*'}$. This retains cross-equation covariance. In the application we use year clusters for response uncertainty and show country-cluster alternatives for slopes. We apply the stated cluster-count correction only. The table uses $t_{J_c-1}$ reference quantiles. The approximation can be poor with 24 dates, serially linked global shocks or weak identification. Country-only clustering has the complementary problem of residual dependence between countries.

\topic{Invert the exclusion test}
We construct the set of consumption slopes consistent with the instrument restriction by testing each candidate value. The algebra below gives the boundaries of this set directly.

Partial out transformed lagged consumption from the transformed vectors for private consumption, income and government consumption. Denote the residuals by $c,y,g$. For candidate $b$ let $v_b=c-by$ and $e_b=v_b-g(g'v_b)/(g'g)$. With one excluded instrument the squared statistic is
\[
 A(b)=\frac{[g'(c-by)]^2}
 {\frac{J_c}{J_c-1}\sum_j(g_j'e_{bj})^2}.
\]
It tests a zero coefficient on $g$ in the auxiliary regression. The calculation uses unrestricted residuals of that auxiliary regression and a cluster variance. It adapts the inversion idea to the stated dependence assumption.

Write $r_{cj}=g_j'e_{0j}$ and $r_{yj}=g_j'(y-g(g'y)/(g'g))_j$. Then $g_j'e_{bj}=r_{cj}-br_{yj}$. With $q=t_{J_c-1,.975}^2J_c/(J_c-1)$ accept precisely where
\[
 [(g'y)^2-q\sum r_{yj}^2]b^2
 +2[q\sum r_{cj}r_{yj}-(g'c)(g'y)]b
 +(g'c)^2-q\sum r_{cj}^2\le0 .
\]
Both fitted quadratic coefficients on $b^2$ are negative. For years the roots are 0.6892 and 1.5221. For countries they are 0.6942 and 1.9632. The accepted values lie outside the open interval between the respective roots. This inversion avoids selecting a grid narrow enough to hide one branch.

The calculation is robust to a weak first stage under valid moment and cluster approximations. It does not repair fiscal endogeneity, a biased transformed dynamic moment or invalid cluster independence. It concerns a single slope and supplies no joint confidence region for all eight coefficients. In particular we do not transform its endpoints into an interval for the ten-year response.

\topic{Construct response uncertainty and assess recovery}
We describe how coefficient uncertainty enters the response intervals and how we measure estimation error across simulated panels.

Let $f_h(\theta)$ return domestic, foreign and total annual ratios, and let $D_h$ be its Jacobian. The year-clustered covariance approximation is
\[
 \widehat V_h=\sum_g (D_h a_g^*)(D_h a_g^*)'.
\]
Table~\ref{tab:interval_subset} reports the resulting intervals for the German experiment. For a cumulative response use $\sum_hD_h$ inside the expression. Summing marginal annual variances would discard the dependence generated by common parameter estimates across dates.

\begin{table}[!htbp]\centering\caption{Year-clustered local uncertainty for Germany. Code 10 labels the sum over dates 0 through 9. Low and high are pointwise 95 percent limits.}\label{tab:interval_subset}\small\setlength{\tabcolsep}{4pt}\renewcommand{\arraystretch}{1.1}\begin{tabular}{@{}lrrrrr@{}}\toprule
h & scope & estimate & se & low & high\\
\midrule
0 & own & 1.567 & 0.940 & -0.378 & 3.513\\
0 & foreign & 0.000 & 0.000 & 0.000 & 0.000\\
0 & total & 1.567 & 0.940 & -0.378 & 3.513\\
1 & own & -0.129 & 0.206 & -0.554 & 0.297\\
1 & foreign & -0.828 & 1.645 & -4.231 & 2.575\\
1 & total & -0.957 & 1.539 & -4.141 & 2.226\\
2 & own & 0.091 & 0.135 & -0.189 & 0.371\\
2 & foreign & 0.380 & 1.018 & -1.727 & 2.486\\
2 & total & 0.471 & 1.142 & -1.892 & 2.834\\
10 & own & 1.513 & 1.162 & -0.890 & 3.916\\
10 & foreign & -0.593 & 1.095 & -2.859 & 1.672\\
10 & total & 0.919 & 0.299 & 0.301 & 1.538\\
\bottomrule\end{tabular}
\end{table}

The simulated panels provide a different measure of error. For target $\tau$ and replication $r$, let $d_r=\hat\tau_r-\tau$. Report the mean error, the square root of the mean squared error and the sample standard deviation of $d_r$ divided by $\sqrt{500}$. The final quantity measures the Monte Carlo precision of the bias estimate. It is unrelated to the sampling uncertainty of the observed German intervention.

The simulation uses the exact moment solution for speed. For the first replication at each panel length the code fits the same generated panel with the package and checks all eight coefficients to numerical tolerance. This guards against discrepancies in lag construction, within centring and column order.

\parttitle{Supplementary empirical results}
The following tables report the annual and country-level results behind the aggregate comparisons in the text. They also show how the estimates change when individual years are omitted.

\subsection{Forecast errors by year}
Table~\ref{tab:annual} breaks down forecast errors by year to identify when the methods differ most.

\begin{table}[!htbp]\centering\caption{GDP change RMSE by holdout date. The static and dynamic procedures share a common lag in 2020.}\label{tab:annual}\small\setlength{\tabcolsep}{4pt}\renewcommand{\arraystretch}{1.1}\begin{tabular}{@{}lrrr@{}}\toprule
Year & Static & Dynamic & Historical mean\\
\midrule
2020 & 8.324 & 8.324 & 8.114\\
2021 & 5.485 & 5.058 & 5.932\\
2022 & 7.161 & 7.280 & 6.112\\
2023 & 4.477 & 3.016 & 2.665\\
2024 & 3.475 & 2.299 & 2.200\\
\bottomrule\end{tabular}
\end{table}

The historical mean yields the smallest GDP forecast error in 2020 and again in each year from 2022 to 2024. The dynamic forecast performs best in 2021, when output rebounds after the contraction of 2020.

The evaluation freezes the slopes and country intercepts in 2019. It uses revised national accounts, the retrospective balanced sample and observed future government consumption. The experiment is therefore a conditional pseudo-out-of-sample test. A real-time design would require historical data vintages, an ex ante membership rule and a forecast or externally supplied path for government consumption.

\pagebreak
\subsection{Reading the country accounts}
Tables~\ref{tab:atlas0} and~\ref{tab:atlas1} pair network characteristics with origin-specific results. Cover is the share of world intermediate exports represented by retained partners. Buyer is the largest retained buyer and Share its normalised weight. Effective buyers is the inverse sum of squared shares. Own, foreign and sum accumulate ten observations per unit of cost. Limit uses the infinite kernel sum. Columns are rounded independently. The final row of each annual scenario is 2024, nine transitions after impact.

\topic{Country accounts from Argentina to Italy}
For the first group of economies, we compare exposure to the largest buyer with the output generated abroad by a domestic intervention.

\begin{table}[!htbp]\centering\caption{Exposure and output ratios for the first 25 economies in code order.}\label{tab:atlas0}\small\setlength{\tabcolsep}{4pt}\renewcommand{\arraystretch}{1.1}\begin{tabular}{@{}lrrrrrrrr@{}}\toprule
ISO & Cover & Buyer & Share & Eff.\ buyers & Own & Foreign & Sum & Limit\\
\midrule
ARG & 0.796 & BRA & 0.266 & 8.980 & 1.488 & -0.288 & 1.200 & 1.200\\
AUT & 0.914 & DEU & 0.341 & 6.697 & 1.489 & -0.650 & 0.839 & 0.840\\
BEL & 0.931 & DEU & 0.200 & 9.285 & 1.493 & -1.219 & 0.274 & 0.276\\
BGD & 0.782 & USA & 0.182 & 11.709 & 1.482 & -0.245 & 1.237 & 1.237\\
BRA & 0.821 & USA & 0.240 & 10.164 & 1.489 & -0.250 & 1.239 & 1.239\\
CAN & 0.928 & USA & 0.758 & 1.724 & 1.521 & -1.605 & -0.084 & -0.083\\
CHE & 0.888 & DEU & 0.246 & 9.919 & 1.488 & -0.530 & 0.958 & 0.959\\
CHL & 0.834 & JPN & 0.226 & 10.289 & 1.483 & -0.537 & 0.946 & 0.947\\
COL & 0.853 & USA & 0.465 & 4.252 & 1.483 & -0.520 & 0.963 & 0.964\\
CRI & 0.730 & USA & 0.423 & 5.019 & 1.482 & -0.764 & 0.718 & 0.719\\
CZE & 0.902 & DEU & 0.358 & 6.269 & 1.491 & -0.568 & 0.923 & 0.924\\
DEU & 0.885 & FRA & 0.115 & 15.823 & 1.513 & -0.593 & 0.919 & 0.921\\
DNK & 0.862 & DEU & 0.152 & 13.105 & 1.487 & -0.611 & 0.875 & 0.876\\
EGY & 0.805 & ITA & 0.201 & 12.614 & 1.482 & -0.251 & 1.232 & 1.232\\
ESP & 0.889 & FRA & 0.181 & 10.692 & 1.494 & -0.507 & 0.987 & 0.989\\
FIN & 0.837 & DEU & 0.149 & 12.842 & 1.485 & -0.723 & 0.762 & 0.763\\
FRA & 0.876 & DEU & 0.163 & 11.700 & 1.502 & -0.541 & 0.960 & 0.962\\
GBR & 0.878 & USA & 0.155 & 13.499 & 1.497 & -0.485 & 1.012 & 1.013\\
GRC & 0.744 & ITA & 0.179 & 12.229 & 1.483 & -0.559 & 0.925 & 0.926\\
HRV & 0.802 & ITA & 0.219 & 9.459 & 1.485 & -0.479 & 1.006 & 1.007\\
HUN & 0.897 & DEU & 0.295 & 8.315 & 1.484 & -0.668 & 0.816 & 0.818\\
IND & 0.695 & USA & 0.255 & 9.381 & 1.484 & -0.101 & 1.383 & 1.383\\
IRL & 0.935 & GBR & 0.227 & 9.777 & 1.485 & -1.007 & 0.478 & 0.479\\
ISR & 0.847 & USA & 0.242 & 10.621 & 1.483 & -0.585 & 0.898 & 0.899\\
ITA & 0.855 & DEU & 0.166 & 12.184 & 1.497 & -0.569 & 0.929 & 0.930\\
\bottomrule\end{tabular}
\end{table}
The table combines a row characteristic of the trade network with a column characteristic of the response matrix. A high buyer share need not imply a large outward response from that supplier. Compare the exposures of Canada and Germany with the effect of their respective programmes abroad.

\topic{Country accounts from Japan to South Africa}
For the remaining economies, we report the same measures so that buyer concentration and domestic and foreign responses can be compared across the full sample.

\begin{table}[!htbp]\centering\caption{Exposure and output ratios for the remaining 25 economies.}\label{tab:atlas1}\small\setlength{\tabcolsep}{4pt}\renewcommand{\arraystretch}{1.1}\begin{tabular}{@{}lrrrrrrrr@{}}\toprule
ISO & Cover & Buyer & Share & Eff.\ buyers & Own & Foreign & Sum & Limit\\
\midrule
JPN & 0.667 & USA & 0.333 & 6.655 & 1.506 & -0.477 & 1.029 & 1.030\\
KAZ & 0.691 & UKR & 0.171 & 11.474 & 1.482 & -0.075 & 1.407 & 1.407\\
KEN & 0.757 & GBR & 0.232 & 9.781 & 1.482 & -0.294 & 1.187 & 1.188\\
KOR & 0.602 & USA & 0.256 & 7.986 & 1.493 & -0.692 & 0.801 & 0.802\\
LUX & 0.945 & DEU & 0.301 & 6.466 & 1.484 & -1.178 & 0.306 & 0.309\\
MAR & 0.893 & FRA & 0.248 & 9.139 & 1.482 & -0.393 & 1.090 & 1.090\\
MEX & 0.929 & USA & 0.779 & 1.631 & 1.506 & -1.222 & 0.284 & 0.285\\
MYS & 0.707 & JPN & 0.249 & 8.034 & 1.491 & -1.559 & -0.067 & -0.065\\
NLD & 0.911 & DEU & 0.219 & 9.865 & 1.493 & -1.045 & 0.448 & 0.449\\
NOR & 0.923 & GBR & 0.153 & 12.432 & 1.486 & -0.422 & 1.063 & 1.064\\
NZL & 0.576 & JPN & 0.299 & 6.897 & 1.482 & -0.377 & 1.105 & 1.106\\
PAK & 0.683 & USA & 0.199 & 12.276 & 1.482 & -0.132 & 1.350 & 1.350\\
PER & 0.843 & USA & 0.338 & 6.757 & 1.482 & -0.315 & 1.168 & 1.168\\
PHL & 0.800 & JPN & 0.302 & 5.544 & 1.485 & -0.713 & 0.772 & 0.773\\
POL & 0.868 & DEU & 0.376 & 6.103 & 1.485 & -0.287 & 1.199 & 1.199\\
PRT & 0.921 & ESP & 0.205 & 9.133 & 1.487 & -0.833 & 0.654 & 0.656\\
ROU & 0.749 & ITA & 0.234 & 9.849 & 1.483 & -0.251 & 1.231 & 1.232\\
SGP & 0.650 & USA & 0.185 & 9.860 & 1.490 & -1.501 & -0.011 & -0.010\\
SVK & 0.904 & CZE & 0.267 & 6.777 & 1.489 & -0.431 & 1.058 & 1.059\\
SVN & 0.851 & DEU & 0.269 & 7.431 & 1.486 & -0.779 & 0.707 & 0.709\\
SWE & 0.887 & DEU & 0.132 & 14.247 & 1.490 & -0.652 & 0.839 & 0.840\\
UKR & 0.500 & USA & 0.137 & 16.814 & 1.483 & -0.626 & 0.856 & 0.857\\
USA & 0.819 & CAN & 0.218 & 10.120 & 1.570 & -0.213 & 1.356 & 1.357\\
VNM & 0.652 & JPN & 0.370 & 5.845 & 1.483 & -0.182 & 1.301 & 1.301\\
ZAF & 0.754 & KOR & 0.130 & 11.764 & 1.483 & -0.460 & 1.023 & 1.024\\
\bottomrule\end{tabular}
\end{table}
The effective number of buyers gives a concentration measure conditional on inclusion. Recover the exposure to each included market relative to the world total by multiplying the row weight by Cover. The resulting matrix is generally substochastic and would define a different intervention model.

\topic{Influence of individual equation years}
Table~\ref{tab:influence} shows how omitting each year affects the fitted coefficients and the implied domestic response on impact.

\begin{table}[!htbp]\centering\caption{Omit one common calendar year from the estimation rows. The reported impact is the implied current domestic response per unit of government consumption.}\label{tab:influence}\small\setlength{\tabcolsep}{4pt}\renewcommand{\arraystretch}{1.1}\begin{tabular}{@{}lrrr@{}}\toprule
omitted & beta & impact & s\\
\midrule
2001 & 0.361 & 1.565 & -0.239\\
2002 & 0.323 & 1.478 & -0.243\\
2003 & 0.357 & 1.556 & -0.236\\
2004 & 0.351 & 1.540 & -0.216\\
2005 & 0.352 & 1.542 & -0.268\\
2006 & 0.402 & 1.671 & -0.243\\
2007 & 0.342 & 1.519 & -0.259\\
2008 & 0.377 & 1.605 & -0.235\\
2009 & 0.333 & 1.499 & -0.301\\
2010 & 0.336 & 1.507 & -0.240\\
2011 & 0.338 & 1.510 & -0.242\\
2012 & 0.304 & 1.438 & -0.244\\
2013 & 0.353 & 1.547 & -0.252\\
2014 & 0.328 & 1.488 & -0.248\\
2015 & 0.348 & 1.534 & -0.236\\
2016 & 0.351 & 1.541 & -0.259\\
2017 & 0.345 & 1.526 & -0.261\\
2018 & 0.367 & 1.580 & -0.252\\
2019 & 0.399 & 1.664 & -0.256\\
2020 & 0.380 & 1.612 & -0.209\\
2021 & -0.073 & 0.932 & 0.079\\
2022 & 0.585 & 2.408 & -0.410\\
2023 & 0.340 & 1.516 & -0.273\\
2024 & 0.347 & 1.532 & -0.280\\
\bottomrule\end{tabular}
\end{table}
Each regression recomputes within means after removing the indicated equation rows. Both the instrument and income are residualised on the remaining sample. The exercise measures sensitivity to joint calendar observations, with the original lag history retained.

\parttitle{Implementation and replication with DynamicPanelSEM}
This guide follows the Python workflow from the source data to the bilateral responses. It shows how to reproduce the German experiment and which calculations to check when adapting the model to another panel.

\subsection{Reproduce the study}
We first set up the replication environment and run the complete analysis to establish a reference for the individual steps below.

Start in the directory containing \code{run_all.py}. The archive contains the source extracts, a copy of the Python modules used here and the complete scripts. The reference environment is Python 3.10 with the versions in \code{requirements.txt}. In a fresh virtual environment run
\begin{lstlisting}[language={}]
python3 -m pip install -r requirements.txt
python3 run_all.py
\end{lstlisting}
The first command requires access to a package repository unless the dependencies are cached. Once dependencies are available the numerical run uses local data. The full command also requires a TeX installation with pdfLaTeX, BibTeX, TikZ, Palatino, listings and the packages in \code{paper/main.tex}. To work on one part only, use
\begin{lstlisting}[language={}]
python3 run_all.py --no-pdf
python3 run_all.py --paper-only
\end{lstlisting}
The first rebuilds empirical results and figures. The second runs the LaTeX toolchain on the existing exhibits. The scripts overwrite generated outputs in this study directory. Preserve a separate copy before experimenting with new data or specifications.

To install \code{DynamicPanelSEM} independently of the replication archive, run
\begin{lstlisting}[language={}]
pip install git+https://github.com/GioCer73/DynamicPanelSEM.git
\end{lstlisting}

\pagebreak
The following interactive examples run in order from the study directory. Add the archived modules and study scripts to the import path in a fresh session.
\begin{lstlisting}
import sys
sys.path[:0] = ["vendor", "scripts"]
import numpy as np
import pandas as pd
from dynamicpanelsem import (
    PanelSEM, Equation, ExogenousPropagationEngine
)
from model import Accounts, load, fit, propagate
panel, levels, W = load()
print(panel.shape, W.shape)
\end{lstlisting}
The panel has 1,250 rows and nine columns. The network has 50 rows and 50 columns. The in-memory objects use short names. The remaining pages explain how the columns map to the equations and how to verify each output.

\topic{Understand the source contract}
Table~\ref{tab:wdi-series} links each national accounts variable to its World Development Indicators (WDI) series code.

\begin{table}[!htbp]
\centering
\caption{World Bank series used to construct the national accounts panel}
\label{tab:wdi-series}
\small
\begin{tabular}{@{}lll@{}}\toprule
Field & WDI series & Definition \\\midrule
Y & \code{NY.GDP.MKTP.KD} & GDP \\
C & \code{NE.CON.PRVT.KD} & Household and NPISH consumption \\
I & \code{NE.GDI.TOTL.KD} & Gross capital formation \\
G & \code{NE.CON.GOVT.KD} & General government consumption \\
X & \code{NE.EXP.GNFS.KD} & Exports of goods and services \\
M & \code{NE.IMP.GNFS.KD} & Imports of goods and services \\\bottomrule
\end{tabular}
\end{table}
NPISH denotes non-profit institutions serving households. The six JSON files include all available World Bank country and aggregate records returned by the 1995--2024 queries. The raw TiVA CSV includes regional and world aggregates. Only the selected ISO codes enter the square network. The counterpart code W is the world total used for coverage.

The data script verifies the hashes in \code{data/manifest.json}. If a file is absent, it attempts to retrieve the documented public endpoint. A revision that changes a stored hash requires review before rebuilding the reference analysis. A new vintage should have its own manifest and a fresh audit.

\begin{lstlisting}
assert not panel.duplicated(["iso", "year"]).any()
assert panel.groupby("iso").size().eq(25).all()
assert panel.groupby("iso").year.diff().dropna().eq(1).all()
assert W.index.equals(W.columns)
assert list(W.index) == list(panel.iso.unique())
assert np.allclose(W.sum(axis=1), 1)
assert np.allclose(np.diag(W), 0)
assert np.allclose(panel.Y, panel.C + panel.I + panel.G
                   + panel.X - panel.M + panel.R)
\end{lstlisting}
A balanced row count alone cannot detect missing years replaced by duplicated dates. The gap test is essential because the package constructs temporal lags by shifting rows within each country. The country order matters when multiplying the weighted outcome and returning it to the panel.

\topic{Specify equations and impose the accounts}
We translate the behavioural restrictions into Python and impose the expenditure identity so that simulated output remains consistent with its components.

An \code{Equation} holds a dependent name, current endogenous regressors, external regressors, a dictionary of lags, excluded instruments and optionally a dictionary of spatial lags. The baseline uses
\begin{lstlisting}
eq = {
    "Y": Equation("Y", list("CIMX"), ["G", "R"], {}, []),
    "C": Equation("C", ["Y"], [], {"C": [1]}, ["G"]),
    "I": Equation("I", [], [], {"I": [1], "Y": [1]}, []),
    "M": Equation("M", [], [], {"M": [1], "Y": [1]}, []),
    "X": Equation("X", [], [], {"X": [1]}, [],
                  spatial_lags={"Y": [1]})
}
model = Accounts(equations=eq, entity="iso", time="year",
                 spatial_spillover=True,
                 spatial_mode="diagonal", W=W, p=1, q=1)
model.fit(panel)
\end{lstlisting}
The study provides \code{Accounts}, a small subclass of \code{PanelSEM} in \code{scripts/model.py}. It overrides two behaviours. First, an empty spatial dictionary means no spatial term. This suppresses the parent class's automatic diagonal fallback. Second, the GDP equation returns fixed coefficients instead of estimating the accounting identity. The other four rows call the parent's estimation method. The parent still builds all structural and reduced matrices.

This distinction is important for reuse. Instantiating the parent directly with these five equation definitions would attempt to estimate the constrained accounting row. A generic derived identity evaluated after simulation would also miss the simultaneous income feedback. Here the constraint enters $B$ before inversion.

For a new system with no fixed row, choose an ordinary \code{PanelSEM} and specify explicitly which spatial defaults you intend. For this study, \code{fit(panel, W)} is a convenience function returning the fitted subclass. The options \code{iv=False} and \code{year=True} implement the lagged-income and annual-effect variants respectively.

\topic{Inspect estimation and the reduced form}
We check the estimator and coefficients for each equation, then inspect the variable ordering and matrices used to propagate shocks.

\begin{lstlisting}
for k in ["C", "I", "M", "X"]:
    row = model.results_[k]
    print(k, row["estimator"], row["params"])
print(model.results_["C"]["weak_iv_fstats"])
print(model.endogenous_variables_)
print(model.exogenous_variables_)
print(model.B_, model.G_)
F = model.F_matrices_[1]
S = model.S_matrices_[1]
np.testing.assert_allclose(model.B_ @ F,
                           model.A_matrices_[1], atol=1e-12)
np.testing.assert_allclose(model.B_ @ S,
                           model.C_matrices_[1], atol=1e-12)
\end{lstlisting}
The package stores the model variables in equation order. Expect Y, C, I, M and X. Country labels are stored in the fitted data. The exogenous order should be inspected before selecting an input column. For the accounting experiment both input columns have the same loading. Their economic paths differ.

The first-stage diagnostic in the package is conventional. For the just-identified application \code{scripts/analysis.py} independently reconstructs the within moment estimates and checks them against the fitted slopes. It uses actual regressors to construct structural errors. The file \code{results/tables/estimates.csv} contains the two cluster calculations, and \code{weak.csv} stores the test polynomial and its roots.

The imposed GDP row has no fitted regression object, standard errors or first stage. Generic reporting methods that expect regression output for every row should be restricted to behavioural equations or replaced by the supplied diagnostic routine. The year-effects subclass is used for slope sensitivity only. It does not extrapolate future year indicators.

\note{Check the instrument by name}{G appears in the GDP input list and in the excluded list of the consumption equation. Adding it to the latter's included regressors would eliminate the exclusion on which this just-identified example relies.}

\topic{Check stability and replicate the holdout}
We verify the transition matrix used in the stability calculation and refit the model on the training sample for the forecast comparison.

\begin{lstlisting}
st = model.analyze_stability()
print(st.summary())
print(st.spectral_radius, st.classification)
H = np.kron(np.eye(len(W)), F) + np.kron(W.values, S)
np.testing.assert_allclose(st.companion_matrix, H)

training = panel.loc[panel.year <= 2019].copy()
trained = fit(training, W)
future = panel.copy()
future.loc[future.year > 2019, "R"] = 0.0
pred = trained.forecast_spatial(
    future, train_end=2019, horizon=5,
    mode="dynamic", refit=False, include_effects=True
)
print(pred[["iso", "year", "actual_Y", "forecast_Y"]].head())
rmse = np.sqrt(((pred.actual_Y - pred.forecast_Y)**2).mean())
print(round(rmse, 3))
\end{lstlisting}
The rounded dynamic GDP error is 5.697. Change the mode to \code{"static"} to use observed lagged outcomes. Leave refitting disabled because the model has already been trained on the required dates. The script compares both forecast arrays with direct matrix updates for every variable and country.

The forecast function requires the external input path. It can calculate actual-versus-predicted pairs because the evaluation frame also contains the realised outcomes. The manual recursion in the replication script makes it possible to verify which values are consumed by the forecasts. In particular, future realised endogenous outcomes do not enter the dynamic updates.

The stability object stores the full companion matrix and eigenvalues. The numerical archive \code{operators.npz} contains the fitted structural and reduced arrays. In that file C denotes the network coefficient matrix. In the panel C denotes consumption. Keeping those objects in separate namespaces avoids confusing their dimensions.

\topic{Supply the entire intervention}
A one-year increase in the level of spending requires two entries in the input array. The first raises spending and the second returns it to its reference level.

\begin{lstlisting}
engine = ExogenousPropagationEngine(model)
i = engine.regions.index("DEU")
j = engine.variables.index("Y")
delta = np.zeros((1, 10, len(W)))
delta[0, 0, i] = 1.0
delta[0, 1, i] = -1.0
response = engine.run("G", delta)
parts = (response.input_effect + response.temporal
         + response.spatial + response.mixed)
np.testing.assert_allclose(parts, response.total, atol=1e-12)
print(response.total.shape)
print(response.max_additivity_error)
\end{lstlisting}
The input axes are experiment, date and destination. Date zero is included. The output adds an outcome axis, giving shape $(1,10,50,5)$ here. The driver name must refer to an exogenous input. The engine selects its fitted loading and handles any explicitly fitted lagged input columns.

The output represents differences in the modelled changes. For GDP levels in billions of 2015 US dollars use
\begin{lstlisting}
base = levels.Y.xs(2015, level="year").loc[engine.regions]
cost = base.iloc[i] / 1e11
gap = response.total[0, :, :, j].cumsum(axis=0)
gap = gap * (base.to_numpy() / 1e11)
own = gap[:, i].sum() / cost
total = gap.sum() / cost
print(own, total - own, total)
\end{lstlisting}
The divisor $10^{11}$ combines 100 points per unit and $10^9$ dollars per billion. The own, foreign and total ratios are approximately 1.513, $-0.593$ and 0.919. Repeat the conversion separately for each class. Using the cumulative sum on the country axis instead of the date axis creates plausible-looking but meaningless paths.

\topic{Run all origins and extract a bilateral result}
We simulate each possible origin and extract the response of Italian output to German spending to illustrate how to read a bilateral result.

\begin{lstlisting}
paths = propagate(model, levels)
italy = paths.query(
    "origin == 'DEU' and destination == 'ITA'"
)
print(italy[["h", "baseline", "scenario", "pct"]])
matrix = paths.pivot_table(
    index="destination", columns="origin",
    values="ratio", aggfunc="sum"
)
print(matrix.loc["ITA", "DEU"])
np.testing.assert_allclose(matrix["DEU"].sum(), total)
\end{lstlisting}
The study wrapper \code{propagate} creates 50 experiments using an identity matrix at date zero and its negative at date one. The origin dimension indexes mutually separate scenarios. This differs from a single experiment that changes all countries' spending at once. The wrapper returns 25,000 rows.

Columns prefixed by \code{change_} contain raw responses in scaled changes. The class columns and \code{total} contain GDP level gaps in billions after integration. The percentage column uses observed GDP at the destination in the corresponding calendar year. Cost is a repeated origin-specific denominator. Summing that column would multiply the programme cost by the number of dates and destinations.

For a joint intervention with different intensities, multiply the dollar response of each origin by its desired increase divided by its original cost and add the resulting destination vectors. This superposition assumes fixed coefficients, scales and weights. If an experiment alters the network or changes a coefficient, rebuild the affected operators before propagating.

\note{Orientation check}{The bilateral table has a row for Italy and a column for Germany. The long file stores origin first. The same scalar must be obtained by summing Italy's ten German-origin ratios or selecting the corresponding matrix cell.}

\topic{Adapt the workflow and audit the result}
The study is split into small scripts with explicit responsibilities. The command-line driver printed on the following pages is the actual file used for replication.
\begin{description}
\item[Data.] \code{scripts/data.py} verifies the extracts, screens countries and writes levels, changes and three trade matrices. The world aggregate is retained separately for the coverage calculation.
\item[Specification.] \code{scripts/model.py} implements the constrained row, equation-specific network lags and batched experiments. This is the first place to look when changing the economic equations.
\item[Estimation.] \code{scripts/analysis.py} fits the model, constructs structural residuals and clustered scores, evaluates forecasts, solves the long-run system and produces the scenarios and alternative designs.
\item[Checks.] \code{scripts/checks.py} inverts the exclusion test, omits individual years and enumerates multi-lag paths. \code{scripts/audit.py} reconstructs all output classes using powers of the stacked matrices.
\item[Simulation.] \code{monte_carlo/experiment.py} uses seed 20261224. Raw replication draws are saved so that alternative summary statistics require no new estimation.
\item[Presentation.] \code{scripts/exhibits.py} reads the numerical files, creates vector figures and writes the tabular fragments included by LaTeX.
\end{description}
The driver checks for unresolved references and overfull boxes. Narrative discussion and rounded values in prose refer to the supplied vintage. Review those passages when replacing data. A successful numerical rerun cannot update an economic interpretation automatically.

The Python package is local to this replication. To compare it with a later checkout in the parent directory use the \code{--live} option on a copy of the study. The replication scripts construct the trade network, impose the accounting identity and compute the weak-instrument diagnostics.

\topic{Complete replication driver}
The listing below shows how the replication script runs the individual stages in sequence. It provides a starting point for rerunning selected steps after a change to the model.

\begingroup
\begin{lstlisting}[basicstyle=\ttfamily\footnotesize]
"""Reproduce the study using the supplied data and package snapshot."""
from pathlib import Path
import argparse, os, sys, subprocess, tempfile

ROOT = Path(__file__).resolve().parent


def run():
    cli = argparse.ArgumentParser(description=__doc__)
    cli.add_argument(
        "--no-pdf", action="store_true", help="Only rebuild data and numerical exhibits"
    )
    cli.add_argument(
        "--paper-only", action="store_true", help="Compile from the existing exhibits"
    )
    cli.add_argument(
        "--live",
        action="store_true",
        help="Use the parent project instead of the archived package",
    )
    args = cli.parse_args()
    os.chdir(ROOT)
    for folder in (
        "data/raw",
        "data/processed",
        "data/spatial_weights",
        "results/tables",
        "results/diagnostics",
        "results/simulations",
        "results/figures",
    ):
        Path(folder).mkdir(parents=True, exist_ok=True)
    lib = ROOT.parent if args.live else ROOT / "vendor"
    sys.path[:0] = [str(lib), str(ROOT / "scripts"), str(ROOT / "monte_carlo")]
    os.environ.setdefault(
        "MPLCONFIGDIR", str(Path(tempfile.gettempdir()) / "panelsem-plot-cache")
    )
    os.environ.setdefault("XDG_CACHE_HOME", tempfile.gettempdir())
    os.environ["MPLBACKEND"] = "Agg"
    if not args.paper_only:
        import data

        data.build()
        import analysis, checks, experiment, exhibits, dynamicpanelsem

        print("Package:", dynamicpanelsem.__file__)
        assert (
            Path(dynamicpanelsem.__file__).resolve().parent == lib / "dynamicpanelsem"
        )
        analysis.main()
        checks.tests()
        experiment.simulation()
        exhibits.main()
        import audit

        audit.verify()
    if not args.no_pdf:
        tex = ["pdflatex", "-interaction=nonstopmode", "-halt-on-error", "main.tex"]
        for command in [tex, ["bibtex", "main"], tex, tex]:
            subprocess.run(command, cwd="paper", check=True)
        log = Path("paper/main.log").read_text(errors="replace")
        if any(
            s in log
            for s in [
                "undefined references",
                "undefined citations",
                "Overfull",
                "multiply defined",
            ]
        ):
            raise RuntimeError("Check paper/main.log for LaTeX warnings")
    print("Replication completed.")


if __name__ == "__main__":
    run()
\end{lstlisting}
\endgroup

\end{document}